\pdfoutput=1
\documentclass[%
 reprint,
 floatfix,
 nofootinbib,
 amsmath,amssymb,
 aps,
 prd,
]{revtex4-2}

\DeclareUnicodeCharacter{2212}{\ensuremath{-}}
\usepackage{graphicx}
\usepackage{subcaption}
\usepackage{amsmath}	
\usepackage{xcolor}
\usepackage{booktabs}
\usepackage{multirow}

\usepackage{threeparttable}

\usepackage{comment}
\usepackage{newtxtext,newtxmath}
\usepackage{xparse}

\newcounter{app}
\renewcommand{\theapp}{\Alph{app}}

\NewDocumentCommand{\appsection}{o m}{%
  \refstepcounter{app}%
  \section*{Appendix \theapp : #2}%
  \IfValueT{#1}{\label{#1}}%
}

\begin{document}

\title{Accelerating Inference of the Neutron Star Equation of State with Normalizing Flows}

\author{Joseph David Quinn-Vitabile}
\affiliation{Department of Physics and Astronomy, University of Wisconsin--Milwaukee, Milwaukee, WI 53211, USA}
\author{Caleb Ogle}
\affiliation{Department of Physics and Astronomy, University of Wisconsin--Milwaukee, Milwaukee, WI 53211, USA}
\author{Jolien Creighton}
\affiliation{Department of Physics and Astronomy, University of Wisconsin--Milwaukee, Milwaukee, WI 53211, USA}
\author{Shaon Ghosh}
\affiliation{Montclair State University, 1 Normal Ave, Montclair, NJ 07043}
\author{Anarya Ray}
\affiliation{Center for Interdisciplinary and Exploratory Research in Astrophysics,
Northwestern University, Evanston, IL 60201}

\begin{abstract}

The neutron star equation of state (EoS) can be probed through observations of binary neutron star coalescences in gravitational waves (GWs), as well as through electromagnetic (EM) observations of pulsars. The tool \texttt{GWXtreme} was developed to perform Bayesian model selection and hierarchical inference from independent GW observations \cite{ghosh_rapid_2021,ray_rapid_2023}, and has since been expanded to perform multi-messenger inference from GW and EM observations \cite{Tamal2026}. However, the kernel density estimation (KDE) likelihood approximation method it uses is a computational bottleneck, as each likelihood evaluation scales with the number of posterior samples per event. This bottleneck poses a significant challenge for future EoS inference to remain inexpensive over a large number of events. To address this challenge, we develop an updated \texttt{GWXtreme} algorithm in which the likelihood approximation is done via normalizing flows (NFs) rather than a KDE. We demonstrate that the NF-based \texttt{GWXtreme} recovers identical constraints on the NS EoS to the KDE-based algorithm under a spectral decomposition parameterization, but does so in a fraction of the runtime. We also show that both methods produce similar Bayes factors for various tabulated EoS, with the NF-based algorithm again reducing the computation time significantly. We project that the relative decrease in runtime for such tasks will only improve with an increasing number of events, positioning our NF-based \texttt{GWXtreme} algorithm as a promising tool for future large-scale analysis. 
 
\end{abstract}

\maketitle
\section{Introduction}
The interior of a neutron star (NS) is comprised of the densest known matter in the universe. Given that supranuclear densities remain inaccessible in current laboratories \cite{ozel_masses_2016}, NS interiors serve as the best candidates for observing matter in such extreme states. After their formation, NS undergo rapid cooling due to neutrino emission, quickly dropping their core temperatures far below the corresponding Fermi temperature for a bulk degenerate fermion gas \cite{brown_rapid_2018,page_rapid_2011}, which allows NS matter to be modeled as a perfect fluid at zero temperature \cite{piekarewicz_relativistic_2026}. The equation of state (EoS) for such matter can be written as a relation between the conserved rest mass density $\rho$ and the pressure $p$ within the star, or equivalently between the NS radius $r$ and mass $m$ \cite{lindblom_determining_1992}\footnote{The second equation can be multi-valued if there is a phase change in the EoS; here we assume it is single-valued.}, 
\begin{equation}
    p = p(\rho) \iff r = r(m).
    \label{eq:eos definition}
\end{equation}
Since the cold matter EoS is believed to be universal, a full understanding of Equation \ref{eq:eos definition}, used alongside the TOV equation for stellar equilibrium \cite{oppenheimer_massive_1939}, would allow us to probe the NS EoS and exotic nuclear physics therein.

Following the first detection in 2015 \cite{abbott2016observation}, gravitational waves (GWs) have provided a new way to study compact objects like NS and their EoS \cite{collaboration_gw170817_2018}. When a binary neutron star (BNS) system coalesces, information on the component stars' EoS-sensitive tidal parameters is imprinted on the observed GW signal as high order post-Newtonian (PN) corrections to the waveform and its evolution \cite{chatziioannou_neutron-star_2020}. These corrections are measurable by ground-based detectors such as LIGO \cite{ligo2015advanced} and Virgo \cite{acernese_advanced_2014}, which have already contributed substantially towards an understanding of the NS EoS from the two currently confirmed BNS events: GW170817 \cite{abbott_gw170817_2017} and GW190425 \cite{collaboration_gw190425_2020}. With the planned A\# upgrades to LIGO facilities \cite{effler2023roadmap}, the completion of LIGO India \cite{saleem_science_2022}, and especially the future construction of next-generation detectors like the Einstein Telescope \cite{punturo_third_2010} and Cosmic Explorer  \cite{evans_cosmic_2023}, the number of annual BNS detections is expected to exceed one hundred thousand \cite{evans_cosmic_2023,singh_exploring_2022}, offering the potential to greatly reduce uncertainties on current GW-based NS EoS constraints. 

Electromagnetic (EM) observations of systems involving NS can also provide information about the EoS. Independent X-ray observations of pulsars from telescopes like the Neutron Star Interior Composition Explorer (NICER) \cite{gendreau_neutron_2016} can provide NS mass-radius profiles, which can be used to directly constrain the EoS per Equation \ref{eq:eos definition}. The collection of pulsar mass-radius profiles is expected to increase dramatically with the launch of the Enhanced X-ray Timing and Polarimetry (eXTP) mission around 2030 \cite{watts_dense_2018}, positioning X-ray observations as another important modality for EoS inference. 

The wealth of future GW data inspired the creation of \texttt{GWXtreme} \cite{ghosh_rapid_2021,ray_rapid_2023}, which is a tool that performs Bayesian inference on BNS events to compare tabulated EoS \cite{read_constraints_2009} and directly constrain the EoS under the assumption of a piecewise polytropic \cite{read_constraints_2009} or spectral decomposition \cite{lindblom_spectral_2010} parameterization. \texttt{GWXtreme} has since been upgraded with the ability to include mass-radius profiles from NICER X-ray observations and radio-based mass estimates (see \citet{Tamal2026}), allowing for multi-messenger EoS inference across many independent events. To perform such inference, \texttt{GWXtreme} relies on kernel density estimation (KDE) formed from posterior samples of tidal parameters or mass-radius profiles to compute approximate evidences. This KDE methodology greatly improved upon the computational costs of previous approaches like that done in \cite{collaboration_model_2020}, which computed evidences via nested sampling over a multi-dimensional parameter space and took up to $O(\text{1 week})$ per EoS evidence calculation. However, evidence calculations with KDE scale with the number of samples used in the construction of the density estimator, meaning that, for future analysis over thousands of events, each with many posterior samples, the current KDE-based \texttt{GWXtreme} algorithm will likely also become too slow for practical use. 

This motivates our work, whereby we aim to further improve \texttt{GWXtreme} by replacing the KDE-based likelihood approximation methodology with a generative neural network known as a ``normalizing flow" (NF) \cite{kobyzev_normalizing_2021}. Functionally, NFs are a series of invertible transformations that allow for extremely fast probability density evaluation, and have thus become increasingly popular tools for Bayesian inference applications, including black hole and NS population parameter estimation (PE) \cite{adamcewicz_fortifying_2026,dax_real-time_2021,dax_real-time_2025,Koehn_2026}, GW signal detection improvements \cite{insley_normalizing_2026,langendorff_normalizing_2023}, cosmological inference \cite{stachurski_cosmological_2024}, and EoS inference~\cite{mcginn2024rapidneutronstarequation,wouters2026scalablesequentialinferenceneutron,wouters2025leveragingdifferentiableprogramminginverse}. Therefore, we overhaul the current \texttt{GWXtreme} algorithm with NFs as the new likelihood approximation scheme, greatly improving its current and future computational cost. We note that the KDE-based algorithm produced results in agreement with previous methods \cite{ray_rapid_2023,collaboration_model_2020}, so our aim is to reproduce such results but at significantly cheaper expenditures. We demonstrate that the NF-based algorithm reproduces identical EoS constraints from real BNS and X-ray observations, as well as mock GW events, at significantly lower runtimes compared to the KDE-based algorithm, making our flow-fitted \texttt{GWXtreme} a promising tool for future accurate and fast large-scale EoS inference. 

This paper is organized as follows: In \S\ref{sec:methods} we detail the relevant  methodology for this work, including Bayesian hierarchical inference (\S\ref{subsec: Hier Inf}), EoS parameterization (\S\ref{subsec:Spec Decomp}), kernel density estimation (\S\ref{subsec:KDE and GWX}), and deep learning methods (\S\ref{subsec:DL}). This is followed by our results, where we compare the two density estimation methods in both runtime and agreement with one another on simulated GW data (\S \ref{subsec:simulated results}) and real multi-messenger data (\S \ref{subsec:multi messenger results}). We conclude with a discussion of these results and future prospects (\S\ref{sec:discussion}).

\section{Methods} \label{sec:methods}

\subsection{Hierarchical Bayesian Inference}
\label{subsec: Hier Inf}
A relevant application of Bayesian analysis is hierarchical inference, in which one can infer properties of the entire population from an ensemble of single event observations. It is assumed that the cold matter EoS at supranuclear densities is universal \cite{lattimer_neutron_2001}, implying that every NS is governed by the same pressure-density relation. If this relation is parameterized as $p = p(\rho,\vec{\gamma})$, with EoS hyperparameters $\vec{\gamma}$, then it's believed that each event contains the same $\vec{\gamma}$. One can construct the posterior of the EoS hyperparameters from $\{d\}$ single event observations via Bayes' theorem, 
\begin{equation}
    p(\vec{\gamma}|\{d\})\propto \pi(\vec{\gamma})\prod_{d_i \in \{d\}} \mathcal{L}_h \left(d_i|\vec{\gamma}\right), 
    \label{eq:gamma post}
\end{equation}
\noindent in which $\pi(\vec{\gamma})$ is the hyperprior and $\mathcal{L}_h(d_i|\vec{\gamma})$ is the hierarchical likelihood of an event $d_i$ given hyperparameters $\vec{\gamma}$. For EoS inference, the hierarchical likelihood $\mathcal{L}_h(d|\vec{\gamma})$ is given by marginalizing the single-event likelihood over the EoS-sensitive parameters. We derive the simplest form of this hierarchical likelihood for both GW and EM data below. 

\subsubsection{Inference on GW Data}
For GW data of BNS mergers, the only parameters sensitive to the EoS are the component tidal deformabilities $\lambda_1 $and $\lambda_2$, which are defined in Appendix \ref{app:tidal-params}. Further, the $\lambda_i$ are functions of the component masses given a choice of EoS (i.e. $\lambda_i = \lambda_i(m_i,\vec{\gamma})$) via Equation \ref{eq:eos definition}. With this, the marginalized hierarchical likelihood can be written as 
\begin{widetext}
\begin{equation}\label{eq:big likelihood}
    \mathcal{L}_h(d_i|\vec{\gamma}) = \int \mathcal{L}(d_i|m_1,m_2,\lambda_1,\lambda_2)\,\pi(\lambda_1,\lambda_2|m_1,m_2,\vec{\gamma})\,\pi(m_1,m_2)\,dm_1\,dm_2\,d\lambda_1\,d\lambda_2,
\end{equation}
\end{widetext}
where $\pi(m_1,m_2)$ is the prior on component masses and $\pi(\lambda_1,\lambda_2|m_1,m_2,\vec{\gamma}) \propto \delta(\lambda_1-\lambda(m_1,\vec{\gamma}))\,\delta(\lambda_2-\lambda(m_2,\vec{\gamma}))$ is the prior on tidal parameters given EoS parameters $\vec{\gamma}$.

The single-event likelihood can be related to the posterior distribution of EoS-sensitive parameters via Bayes' theorem, 
\begin{equation}
    \mathcal{L}(d_i|m_1,m_2,\lambda_1,\lambda_2) \propto \frac{p(m_1,m_2,\lambda_1,\lambda_2|d_i)}{\pi_{PE}(m_1,m_2,\lambda_1,\lambda_2)},
\end{equation}
where the posterior $p$ is available from single-event PE samples and $\pi_{PE}$ denotes the prior assumed by the PE pipeline in obtaining these samples. 

 With this, we reparameterize in terms of the following mass and tidal parameters (also defined in Appendix \ref{app:tidal-params}): chirp mass $ \mathcal{M}(m_1,m_2)$, mass ratio  $q(m_1,m_2)$ with $m_1>m_2$, combined dimensionless tidal deformability $ \tilde{\Lambda}(m_1,m_2,\lambda_1,\lambda_2)$ , and the auxiliary tidal parameter $\delta\tilde{\Lambda}(m_1,m_2,\lambda_1,\lambda_2)$. Under this reparameterization, we have 

\begin{widetext}
\begin{equation}\label{eq:big tidal likelihood}
    \mathcal{L}_h(d_i|\vec{\gamma}) \propto \int \frac{p(\mathcal{M},q,\tilde{\Lambda},\delta\tilde{\Lambda})}{\pi_{PE}(\mathcal{M},q,\tilde{\Lambda},\delta\tilde{\Lambda})}\pi(\tilde{\Lambda},\delta\tilde{\Lambda}|\mathcal{M},q,\vec{\gamma})\,\pi(\mathcal{M},q)\,d\mathcal{M}\,dq\,d\tilde{\Lambda}\,d\delta \tilde{\Lambda}.
\end{equation}
\end{widetext}

From here, a number of simplifying assumptions can be made: 1. We may perform PE using a prior that is uniform in the tidal parameters such that $\pi_{PE}(\mathcal{M},q,\tilde{\Lambda},\delta\tilde{\Lambda}) \propto \pi_{PE}(\mathcal{M},q)$. 2. The auxiliary tidal parameter $\delta\tilde{\Lambda}$ can be ignored due to it entering the waveform at a higher PN order than $\tilde{\Lambda}$, where even then it is a subdominant parameter. 3. The chirp mass dependence can be approximated as a delta function about the mean chirp mass from the PE samples $\bar{\mathcal{M}}$ since the posterior is tightly constrained to this value, thus $\pi(\mathcal{M},q, \tilde{\Lambda}, \delta \tilde{\Lambda}) \propto \pi(q, \tilde{\Lambda})\,\delta(\mathcal{M}-\bar{\mathcal{M}})$ and $\pi(\tilde{\Lambda}|\mathcal{M},q,\vec{\gamma})=\delta(\tilde{\Lambda}-\tilde{\Lambda}(\mathcal{M},q,\vec{\gamma}))$. For a more detailed discussion of these choices, we refer to \citet{ray_rapid_2023}. Under these assumptions, Equation~\ref{eq:big tidal likelihood} reduces greatly to 

\begin{equation}\label{eq:simple likelihood gw with priors}
    \mathcal{L}_h(d_i|\vec{\gamma}) \propto \int \frac{p(q,\tilde{\Lambda}(\bar{\mathcal{M}},q,\vec{\gamma})|d_i)}{\pi_{PE}(q)}\,\pi(q)\,dq, 
\end{equation}
which is a one-dimensional integral and can thus be evaluated far more efficiently than Equation \ref{eq:big likelihood}. Finally, we take our inference prior on $q$ to be equal to the PE prior, so we are left with

\begin{equation}\label{eq:simple likelihood gw}
    \mathcal{L}_h(d_i|\vec{\gamma}) \propto \int p(q,\tilde{\Lambda}(\bar{\mathcal{M}},q,\vec{\gamma})|d_i)\,dq. 
\end{equation}

Following \cite{ghosh_rapid_2021}, we use a PE dataset for GW170817 obtained under a narrow prior motivated by the observed galactic BNS population. This prior assumes the component NS masses are independently Gaussian distributed with mean $1.33 \text{ M}_\odot$ and standard deviation $0.09 \text{ M}_\odot$, while the component spin parameters are constrained to $\chi \leq 0.05$. For GW190425, we use a broad prior which assumes a uniform mass distribution between $0.7 \text{ M}_\odot$ and $3.0 \text{ M}_\odot$ and a uniform spin distribution between $0$ and $0.7$. We focus primarily on results that use the narrow prior for GW170817 due to this prior being more constraining and appropriate given the higher SNR of GW170817 over GW190425. However, we also report on an analysis using the broad prior for both GW170817 and GW190425 in Appendix~\ref{app: broad prior results}.

\subsubsection{Inference on X-ray Data}

We also include X-ray data in the form of mass-radius profiles of pulsars as measured by NICER, one of which was the isolated star PSR J0030+0451 \cite{miller_psr_2019}, and the others existing in a binary with another companion (e.g. white dwarfs), namely PSR J0437-4715 \cite{miller_radius_2026} and PSR J0740+6620 \cite{miller_radius_2021}. The two observable parameters related by the EoS for a pulsar are its mass $M$ and radius $R$, since a chosen EoS $\vec{\gamma}$ implies $R = R(M,\vec{\gamma})$ through the TOV equations, giving the prior relation 

\begin{equation}
    \pi(R|M,\vec{\gamma}) = \delta(R - R(M,\vec{\gamma})).
\end{equation}

The hierarchical likelihood in Equation \ref{eq:gamma post} can therefore be written as

\begin{equation}
    \mathcal{L}_h (d_i|\vec{\gamma}) = \int 
    \mathcal{L}(d_i|M,R)\,\pi(M)\,\delta(R-R(M,\vec{\gamma}))\,dR\,dM.
\end{equation}
Integrating over the delta function and applying Bayes' Theorem reduces this to a one-dimensional integral,

\begin{equation}
    \mathcal{L}_h (d_i|\vec{\gamma}) \propto \int 
    \frac{p(M,R(M,\vec{\gamma})|d_i)}{\pi_{PE}(M,R(M,\vec{\gamma}))} \pi(M)dM.
    \label{eq: xray mid hier like}
\end{equation}

As in the case of GW data, this posterior $p(M,R|d_i)$ is accessible from single-event PE samples, and $\pi_{PE}$ denotes the prior assumed by the NICER PE pipeline in obtaining these samples. For each event, $\pi_{PE}$ was assumed to be uniform in $R$, hence $\pi_{PE}(M,R)\propto\pi_{PE}(M)$. The form of $\pi_{PE}(M)$ is unique for each event, and depends on whether radio data was available to provide additional mass constraints; the assumed form for the events listed above is reported in Table~\ref{tab:nicer mass priors}. For this work, we assume the same mass priors for each event as was used in obtaining the PE samples, so that $\pi(M) = \pi_{PE}(M)$ and Equation~\ref{eq: xray mid hier like} simplifies to


\begin{table}
    \centering
    \begin{tabular}{|c|c|}
    \hline
        PSR & $\pi_{PE}(M) ~~[M_{\odot}]$ \\ 
    \hline
        J0030+0451 & $\mathcal{U}(1.0,2.4)$ \\
        J0437-4715 & $\mathcal{N}(1.418,0.044^2)$ \\
        J0740+6620 & $\mathcal{N}(2.08,0.09^2)$\\
    \hline
    \end{tabular}
    \caption{The priors used for $(M, R)$ sample generation for each pulsar observation. Uniform and normal distributions are denoted by $\mathcal{U}$ and $\mathcal{N}$ respectively.}
    \label{tab:nicer mass priors}
\end{table}

\begin{equation}
    \mathcal{L}_h (d_i|\vec{\gamma}) \propto \int p(M,R(M,\vec{\gamma})|d_i)\,dM.
    \label{eq: simple likelihood xray}
\end{equation}


 \subsection{EoS Parameterization and Priors}
\label{subsec:Spec Decomp}


When empirically studying the NS EoS, it has been shown that the use of a parameterized EoS can simplify calculations and allow for clear analysis frameworks with minimal degrees of freedom \cite{read_constraints_2009}. We employ the the spectral decomposition parameterization, which represents the adiabatic index itself as a truncated power series, 

\begin{equation}
    \ln \left( \Gamma \right) = \sum_{k=0}^3 \gamma_k \left[\ln\left( \frac{p}{p_0}  \right)\right]^k,
    \label{eq:spectral decomp}
\end{equation}
in which the $\gamma_k$ are spectral indices and $p_0$ is the minimum pressure in the domain where this representation is to be used. We follow previous work \cite{ray_rapid_2023,carney_comparing_2018} in selecting $k\in\{0,1,2,3\}$ and $p_0=5.37\times10^{34}\text{dyn cm}^{-2}$, below which the EoS is stitched to the SLY EoS \cite{douchin_unified_2001}.


 The choice of the hyperprior $\pi(\vec{\gamma})$ in Equation \ref{eq:gamma post} allows for the inclusion of existing NS physics knowledge. Following \cite{carney_comparing_2018}, the prior on $\vec{\gamma}$ is set such that several requirements are satisfied. Primarily, thermodynamic stability ($de/dp > 0$, with $e$ the total energy density \footnote{The energy density $e$ is computed via the thermodynamic relation $$\frac{de}{dp} = \frac{e+p}{p\Gamma(p,\vec{\gamma})}.$$}) is enforced by constraining $\Gamma(p,\vec{\gamma})\in[0.6,4.5]$ together with the uniform priors $\gamma_0 \in [0.2,2]$, $\gamma_1 \in[-1.6,1.7]$, $\gamma_2 \in [-0.6,0.6]$, and $\gamma_3 \in[-0.02,0.02]$. We also require that the maximum mass supported by an EoS is at least in agreement with observations of PSR J1614-2230 \cite{demorest_shapiro_2010}, which measured $M \approx 1.97 M_{\odot}$. We note that this maximum mass is outdated, as PSR J0952-0607 \cite{romani_psr_2022} was measured in 2022 to have a mass $M \approx 2.35 M_{\odot}$. However, the use of $M_{max} \geq 1.97 M_{\odot}$ makes our analysis consistent with that from the KDE-based \texttt{GWXtreme} paper \cite{ray_rapid_2023}, which compared its results to earlier analyses conducted before the observation of PSR J0952-0607. In addition, causality requires that the speed of sound $v_s = \sqrt{dp/de}$ everywhere within the NS matter is less than the speed of light $c$. We loosely enforce this condition with a buffer of 10\% to account for some causal EoS models to be fitted by acausal spectrally parameterized EoS, and enforce the condition at the central pressure $p_c$ of the most massive NS supported by the EoS. In all, the prior takes the form
 \begin{equation}\label{eq:gamma prior}
     \pi(\vec{\gamma}) \propto  
     \begin{cases}
         1 \ \ \ \  \text{ if } \gamma_0 \in [0.2,2],\gamma_1 \in[-1.6,1.7],\gamma_2 \in [-0.6,0.6],\\
        \ \ \ \  \hspace{20pt}\gamma_3 \in[-0.02,0.02], \Gamma(p,\vec{\gamma})\in[0.6,4.5],\\
        \ \ \ \ \hspace{20pt}v_s(p_c,\vec{\gamma}) <1.1c, M_{max}(\vec{\gamma}) \geq 1.97 M_{\odot} ,\\
         0 \ \ \ \ \text{ else}.
     \end{cases}
 \end{equation}

\subsection{Kernel Density Estimation}
\label{subsec:KDE and GWX}
The original version of the \texttt{GWXtreme} algorithm approximated the posterior in Equations \ref{eq:simple likelihood gw} and \ref{eq: simple likelihood xray} via a 2D Gaussian kernel density estimation (KDE). For an event with $n$ total data points of the form $d=\{(x_i,y_i)\}_{i=1}^n$, the KDE evaluated at a point $(x^*,y^*)$, denoted $\hat{p}_h(x^*,y^*|d)$, is given by
\begin{equation}\label{eq:2D KDE}
    \hat{p}_{h}(x^*,y^*|d) = \frac{1}{2\pi nh^2}\sum_{i=1}^n \exp \left( -\frac{(x^*-x_i)^{2} + (y^*-y_i)^{2}}{2h^2} \right),
\end{equation}
in which $h >0 $ is the bandwidth parameter. While many methods of selecting an appropriate bandwidth parameter exist, we follow the widely used Scott's selection rule \cite{terrell_variable_1992}
\begin{equation}
    h = n^{-1/(D+4)},
\end{equation}
in which $n$ is the number of data points of dimension $D$. 

To perform the integrals in Equations \ref{eq:simple likelihood gw} and \ref{eq: simple likelihood xray}, one must evaluate Equation \ref{eq:2D KDE} over a discrete number of steps in either $q$ or $M$. To compute the integral in $N_i$ discrete steps for an event with $n$ total data points, the KDE scales as $O(N_i\times n)$. With typical dataset sizes of order $n=10^4$ samples, each additional event incorporated in a joint inference with the KDE introduces significant computational cost. Given that the number of observed BNS events and pulsars is expected to grow rapidly with next generation detectors, this scaling relation necessitates a faster multi-messenger likelihood evaluation framework that is independent of data size. 
\subsection{Deep Learning}
\label{subsec:DL}
We propose a repurposed version of the \texttt{GWXtreme} architecture, whereby the KDE likelihood evaluation method is replaced by a neural network called a normalizing flow (NF). As we will detail, NF-based likelihood evaluations scale independent of the number of training data points, making them much more computationally efficient than a KDE. In this subsection, we broadly discuss NFs and the particular composite transformations utilized for this project, as well as the training methodology we used.

\subsubsection{Normalizing Flows}
\label{subsec:NF}
Normalizing flows are a class of flexible probabilistic models used to construct a model distribution $q(\mathbf{x})$ that approximates the ``true" distribution $p(\mathbf{x})$ of some continuous random variable $\mathbf{x}$ \cite{kobyzev_normalizing_2021,papamakarios_normalizing_2021}. This is done by constructing an invertible and differentiable transformation $f:\mathbf{u}\mapsto \mathbf{x}$ that maps samples $\mathbf{u}$ from a ``base" distribution $p_u(\mathbf{u})$ to samples $\mathbf{x}$ from $q(\mathbf{x})$. The inverse $f^{-1}$ is also differentiable, hence the probability density $q(\mathbf{x})$ can be computed by the change of variables formula 
\begin{equation}
    q(\mathbf{x}) = p_u\left( f^{-1}(\mathbf{x})\right)|\det J_{{f^{-1}}}|.
    \label{eq: flow density}
\end{equation}
The base distribution $p_u(\mathbf{u})$ is chosen such that its density is easy to evaluate; we choose $p_u(\mathbf{u})$ to be a standard Gaussian $\mathcal{N}(\mathbf{0},\mathbf{I})$. Therefore, if the Jacobian $J_{f^{-1}}$ has a tractable determinant, the density $q(\mathbf{x})$ can be rapidly computed by evaluating the simpler density $p_{u}(\mathbf{u})$. 



\subsubsection{Masked Autoregressive Transforms}
\label{subsec:MAF}

For $\mathbf{x}\in\mathbb{R}^D$, the joint density $q(\mathbf{x})$ can be written as a product of autoregressive conditionals,
\begin{equation}
    q(\mathbf{x}) = \prod_{i=1}^D q(x_i | \mathbf{x}_{1:i-1}).
\end{equation} Following \cite{papamakarios_masked_2017}, we choose the function $f$ in Equation 
\ref{eq: flow density} to be autoregressive by modeling $x_i$ as a parametric Gaussian such that 
\begin{equation}
q(x_i|\mathbf{x}_{1:i-1}) = \mathcal{N}(x_i|\mu_i,\exp(2\alpha_i)).
\end{equation}
Here, $(\mu_i,\alpha_i)$ are the parameters belonging to the $i^{\text{th}}$ conditional and depend on $\mathbf{x}_{1:i-1}$, i.e. $(\mu_i,\alpha_i) = g_i(\mathbf{x}_{1:i-1})$. The functions $g_i$ are realized as a single feedforward neural network $g : \mathbb{R}^D \to \mathbb{R}^{2D}$, with $g(\mathbf{x}) = (\mu_1,\alpha_1,\dots,\mu_D,\alpha_D )$. The Gaussian conditional above is equivalent to the affine transformation
\begin{equation}
    x_i = u_i\exp(\alpha_i)+\mu_i
    \label{eq:x_i}
\end{equation} 
with $u_i \sim \mathcal{N}(0,1)$, thus defining $f:\mathbf{u}\mapsto \mathbf{x}$. Note that this relation is easily invertible,
\begin{equation}
    u_i =  (x_i - \mu_i) \exp(-\alpha_i).
    \label{eq:u_i}
\end{equation}
The conditioning of parameters $\mu_i$ and $\alpha_i$ on $\mathbf{x}_{1:i-1}$ means $u_i$ depends only on $\mathbf{x}_{1:i}$, and hence the Jacobian of $f^{-1}$ is lower triangular with determinant 

\begin{equation}
    |\det J_{{f^{-1}}}| = \exp\left( -\sum_i \alpha_i\right).
    \label{eq:masked auto jacobian}
\end{equation}
With this, the probability density in Equation~\ref{eq: flow density} is given by

\begin{equation}
    q(\mathbf{x}) = \prod_{i=1}^{D} \mathcal{N}(x_i | \mu_i,\exp(2\alpha_i)) = \prod_{i=1}^D \mathcal{N}(u_i | 0,1) \exp(-\alpha_i).
    \label{eq:flow construction}
\end{equation}

We implement $g$ as a masked autoencoder for distribution estimation (MADE) \cite{germain_made_2015}, which is a feedforward network architecture that enforces autoregressive conditioning on the outputs through binary masking and computes all $\mu_i$ and $\alpha_i$ with a single forward pass $g(\mathbf{x})$. Note that composing $K$ invertible and differentiable transformations produces a composition $f = f_K \circ f_{K-1} \cdots \circ f_1$ that is also invertible and differentiable. Thus, Equation~\ref{eq: flow density} still holds for such a composition $f$, and we can improve the expressivity of our flow construction in Equation~\ref{eq:flow construction} by stacking several transformation. With each layer implemented as a MADE, the resulting model is referred to as a masked autoregressive flow (MAF)~\cite{papamakarios_masked_2017}. We utilize masked affine autoregressive transforms from the \texttt{Zuko}~\cite{rozet2022zuko} PyTorch library to implement our MAF. 

Since a single forward pass determines all transform parameters $\mu_i$ and $\alpha_i$, MAFs are extremely efficient in computing probability densities, making them ideal candidates for our Bayesian inference computations. Specifically, to compute an integral over $N_i$ discrete steps the MAF scales as $O(N_i\times N_d)$, with $N_d$ being the dimensionality (number of layers and hidden features) of the network. Notably, this is independent of the number of data points per event, making MAFs a much more viable candidate for many-event likelihood analysis compared to KDE.


\subsubsection{Training and Hyperparameters}
To train our MAF, we utilize the forward Kullback-Leibler (KL) divergence \cite{Goodfellow-et-al-2016} between the true distribution $p(\mathbf{x})$ and MAF distribution $q_{\theta}(\mathbf{x})$,
\begin{equation}
    D_{KL}\left( p(\mathbf{x}) , q_{\theta}(\mathbf{x})\right) = \text{E}_{\mathbf{x} \sim p(\mathbf{x})}\left[ \log \left(\frac{p(\mathbf{x})}{q_{\theta}(\mathbf{x})}\right) \right],
\end{equation}
in which $\theta$ represent the MAF's trainable parameters (weights and biases). The probability density $q_{\theta}(\mathbf{x})$ is computed with the MAF via Equation \ref{eq: flow density}, and we minimize the KL divergence with respect to $\theta$. Evaluating the expectation over the posterior samples, this is equivalent to minimizing

\begin{equation} D_{KL} = 
    -\frac{1}{N}\sum_{n=1}^N \log q_{\theta}(\mathbf{x}_n),
\end{equation}
which is the negative log likelihood of data $\mathbf{x}$ under the NF distribution $q_{\theta}(\mathbf{x})$. 

Using this loss function ($D_{KL}$), we utilize the \texttt{Adam} stochastic gradient-based optimizer \cite{kingma2017adammethodstochasticoptimization} with a cosine annealing learning rate scheduler \cite{noauthor_cosineannealinglr_nodate} and early-stopping to mitigate over-fitting. The optimizer and NF hyperparameters are summarized in Table \ref{tab:hyperparams}. For each event, we used an $80\%-10\%-10\%$ split of the posterior samples into training, testing, and validation sets respectively. With this procedure, training a flow model for a single event takes $\sim$ 5 minutes (on CPUs) and $\sim$ 200 KB on disk for storage, so our implementation remains scalable for many-event EoS inference runs. Furthermore, we export our trained MAF models via the Open Neural Network Exchange (ONNX) format and leverage the ONNX runtime~\cite{onnxruntime} in our implementation, meaning that using flows for inference with \texttt{GWXtreme} does not incur GPU- or training library-based dependencies.

\begin{table}[h]
    \centering
    \begin{tabular}{|c|c|}
    \hline
    Hyperparameter & Value\\
    \hline
      $\eta$ & $8\times10^{-5}$\\
      $\beta_1$ & $0.9$\\
      $\beta_2$ & $0.999$\\ 
      $T_{max}$ & $100$\\
      $\eta_{min}$ & $10^{-8}$\\
      max\_norm & $25.0$\\
      Batch Size & $200$\\
      Epochs & $100$ \\
      Layers & $6$ \\
      Hidden Features & 64\\

      \hline
    \end{tabular}
    \caption{Hyperparameters utilized during training: learning rate ($\eta$) and beta parameters ($\beta_1$,$\beta_2$) are arguments for the \texttt{Adam} optimizer, maximum number of iterations ($T_{max}$) and minimum learning rate ($\eta_{min}$) are arguments for the cosine annealing scheduler, ``max\_norm" is the maximum value used for gradient clipping, ``Epochs" is the number of training iterations, ``Layers" and ``Hidden Features" refer to the dimensionality of each NF. The \texttt{Optuna} algorithm \cite{akiba_optuna_2019} was used to select the learning rate and number of layers, which found the configuration that minimized validation loss.}  
    \label{tab:hyperparams}
\end{table}

\section{Results}
\label{sec:Results}

We now compare the KDE-based and NF-based versions of \texttt{GWXtreme} in two tasks: computing Bayes factors between different tabulated EoS, and constraining the EoS directly in pressure-density space under a spectral decomposition parameterization. The goal in both tasks is to produce agreeable results between density estimators given that the KDE method has been shown to agree with more robust methods such as nested sampling \cite{collaboration_model_2020}, but to reduce the runtime with the flow-based version. 

Given that some event files greatly exceed the number of points necessary for accurate inference, e.g. PSR J0740+6620 with 1.6 million samples, we down-sample files with $N_s > 25,000$ data points when constructing each KDE by keeping every $\lfloor \frac{N_s}{25,000} \rfloor$-th point. This is done to minimize computation time while still maintaining prominent features of the data, as evaluating a single evidence integral on entire datasets with the KDE can take $O$(hrs), rendering it impractical for most applications. However, we note that we train each NF on complete data files since this cost can be absorbed upfront during training and does not impact the density evaluation speed. The number of posterior samples corresponding to each event is reported in Table~\ref{tab:integration bounds}. For both the KDE- and flow-based algorithms, we enforce bounds on the density by transforming $\tilde{\Lambda}, q \to \ln{\tilde{\Lambda}}, \ln{(q/(1-q)})$ or $M, R \to \ln{M}, \ln{R}$ and performing density estimation on the resulting unbounded space. 

\begin{table}[h]
    \centering
    \begin{tabular}{|c|c|c|}
    \hline
    Event & Integral Bounds & $N_s$\\
    \hline
      GW170817 & $q_{min}, q_{max} = 0.70, 1.00$ & $12,410$\\
      GW190425 & $q_{min}, q_{max} = 0.14, 1.00$ & $17,350$ \\
      PSR J0030+0451 & $M_{min}, M_{max} = 1.01, 2.14 \text{ M}_{\odot}$ & $41,504$\\ 
      PSR J0437-4715 & $M_{min}, M_{max} = 1.30, 1.53 \text{ M}_{\odot}$ & $188,745$\\
      PSR J0740+6620 & $M_{min}, M_{max} = 1.69, 2.40 \text{ M}_{\odot}$ & $1,600,921$\\
      \hline
    \end{tabular}
    \caption{Bounds used for the evidence integrals of Equations \ref{eq:simple likelihood gw} and \ref{eq: simple likelihood xray}, and posterior samples ($N_s$) corresponding to each event. For integration bounds, we use the minimum and maximum values of the relevant integration parameter from its PE samples for each event.}  
    \label{tab:integration bounds}
\end{table}

Bayes factors (BFs) were computed in reference to a fiducial EoS, SLY \cite{douchin_unified_2001}, of the form $\mathcal{Z}(\mathcal{E}) / \mathcal{Z}$(SLY), where $\mathcal{E}$ is one of the tabulated EoS listed in the leftmost column of Table \ref{tab:bf_combined} in Appendix \ref{app: BFs}. To compute $\mathcal{Z}(\mathcal{E})$, we follow the methods described in \cite{ghosh_rapid_2021}, whereby evidences are given by Equation \ref{eq:simple likelihood gw} and Equation \ref{eq: simple likelihood xray}, but $\tilde{\Lambda}$ and $R$ are determined by the chosen EoS instead of being functions of hyperparameters $\vec{\gamma}$. We compute these evidence integrals using trapezoidal integration over $N_i=1000$ steps, and we set the integration bounds to be the minimum and maximum values of the integration parameter from its PE samples. We note the values of the integration bounds for each of the five real events used in our analysis in Table~\ref{tab:integration bounds}.

Following the bootstrapping approach in \cite{ghosh_rapid_2021}, we estimate uncertainty for the KDE-based algorithm by resampling the KDE many times (here, 100), forming a new KDE on each set of samples, and recomputing the BFs over each one to produce a distribution of results. We parallelize these re-computations over 32 CPU cores using the \texttt{Ray} library \cite{moritz_ray_2018}. The uncertainty in the BFs is taken to be twice the standard deviation of these values given the over-smoothing bias that arises when resampling the KDE. A similar approach is used for the flow-based algorithm, whereby we train an ensemble of 100 flows for each event and compute BFs with each one, taking the standard deviation of these values as the uncertainty. We find parallelization to be unnecessary when computing BFs with the flow-based algorithm.

To directly constrain the EoS, we assume a spectral decomposition parameterization with four indices, $\vec{\gamma} = \{\gamma_0,\gamma_1,\gamma_2,\gamma_3 \}$. We use the package \texttt{emcee} \cite{foreman-mackey_emcee_2013} to perform MCMC sampling of the $\vec{\gamma}$ posterior using the hyperprior defined in Equation \ref{eq:gamma prior}. We parallelize \texttt{emcee} over 32 CPU cores to sample the hyperposterior with 500 walkers, each taking 100 steps, producing $N_{samp}=50,000$ total $\vec{\gamma}$ samples. Then, for each value of $\rho$ we evaluate $N_{samp}$ pressures, giving a set of values $\{ p(\rho,\vec{\gamma}_j)\}$ , with $\vec{\gamma}_j \in \{ \vec{\gamma}_j\}_{j=1}^{N_{samp}}$. With this set, we compute the median, 5 and 95 percent quantiles and plot them against $\rho$ as shown below. Further, once a $\vec{\gamma}_j$ sample is drawn, we use the package \texttt{lalsimulation} \cite{lalsuite} to compute the dimensionless deformability $\Lambda (m,\vec{\gamma}_j)$ for a NS with $m=1.4M_{\odot}$ as an additional metric for how well the EoS is constrained. A histogram can thus be made by computing $\Lambda (m=1.4M_{\odot},\vec{\gamma}_j)$ for each $\vec{\gamma}_j$, and a more narrow distribution can be interpreted as a more constrained EoS.

\subsection{Simulated GW Data Results}
\label{subsec:simulated results}
We first report our results from a joint analysis on 16 simulated GW BNS events. These events are constructed using BNS masses drawn from the observed Galactic BNS population and astrometric parameters drawn uniformly in sky position, orientation, and co-moving volume within a luminosity distance range of 30 Mpc to 200 Mpc. The \textsc{TaylorF2} waveform was used to inject GW signals following this parameter distribution into noise realizations characteristic of the LIGO-Virgo-KAGRA network at O4 sensitivity. In these simulations, APR4\_EPP serves as the fiducial EoS which we use to assess the accuracy of our results. Each event file contains approximately $25,000$ to $40,000$ posterior samples after down-sampling as detailed in the previous subsection. Greater detail on the creation of this BNS injection set is provided in \cite{ray_rapid_2023}.
\begin{figure}
\centering
\includegraphics[width=0.48\textwidth]{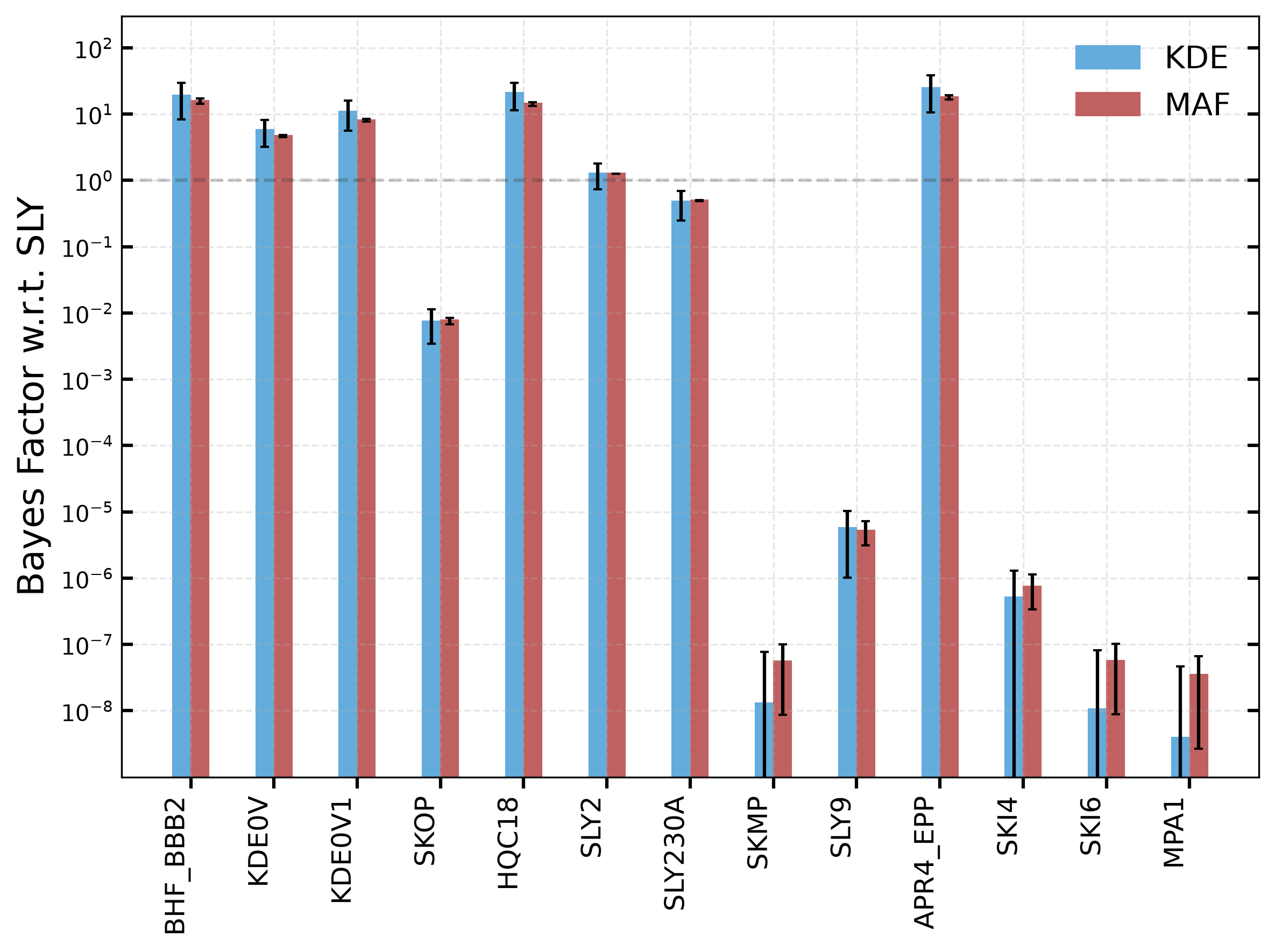}
\includegraphics[width=0.48\textwidth]{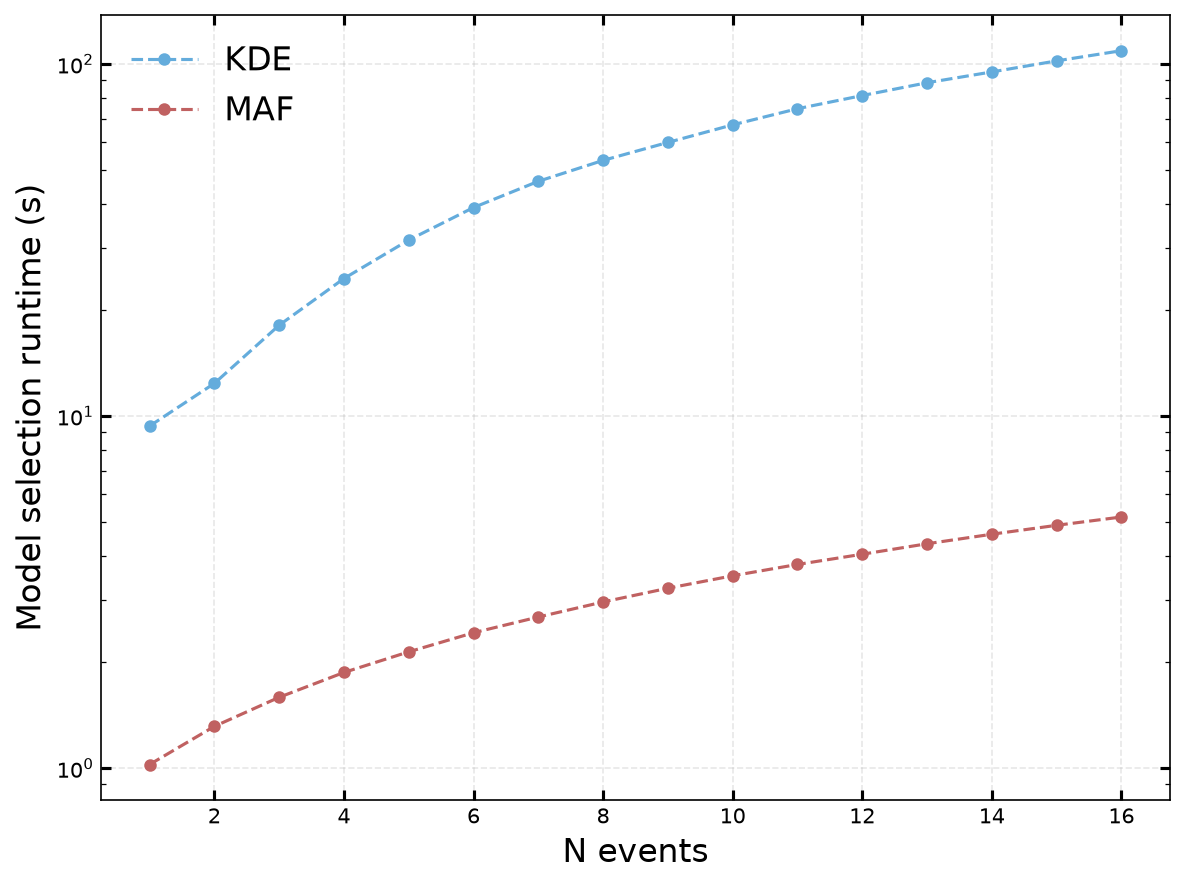}
\caption{Top: Bayes factors for a set of tabulated EoS obtained from the KDE- and MAF-based variants of \texttt{GWXtreme} applied to a joint analysis of 16 simulated GW BNS events. Bottom: Comparison of runtimes for Bayes factor computation (``Model selection") as a function of the number of included events between the KDE and MAF.}
\label{fig:mock BFs}
\end{figure}

The top panel of Figure~\ref{fig:mock BFs} shows the BFs computed by each density approximation method for a set of 13 tabulated EoS, each with error bars computed as detailed above. We find that all of the NF-based BFs fall within the error bars of the KDE-based factors, demonstrating that the flow-based algorithm maintains the accuracy of the KDE-based algorithm. All BFs and their uncertainties  are reported in Appendix \ref{app: BFs}. We note that some BFs listed there are not plotted, as exceptionally stiff EoS produce evidences that are orders of magnitude smaller than the fiducial SLY, reaching exceptionally small values when multiplied across 16 events; such BFs would be invisible in a plot like Figure~\ref{fig:mock BFs}.  The bottom panel of Figure \ref{fig:mock BFs} shows the compute time to produce these BFs as a function of the number of events. We find that the NF-based method reduces the compute time compared to the KDE by a factor of $\approx 5$ for one event and $\approx 20$ for 16 events. This reduction demonstrates one of the primary motivations for this work. We note that no error bars are reported for these runtimes since the evidence calculations are deterministic. 

\begin{figure}
\centering
\includegraphics[width=0.48\textwidth]{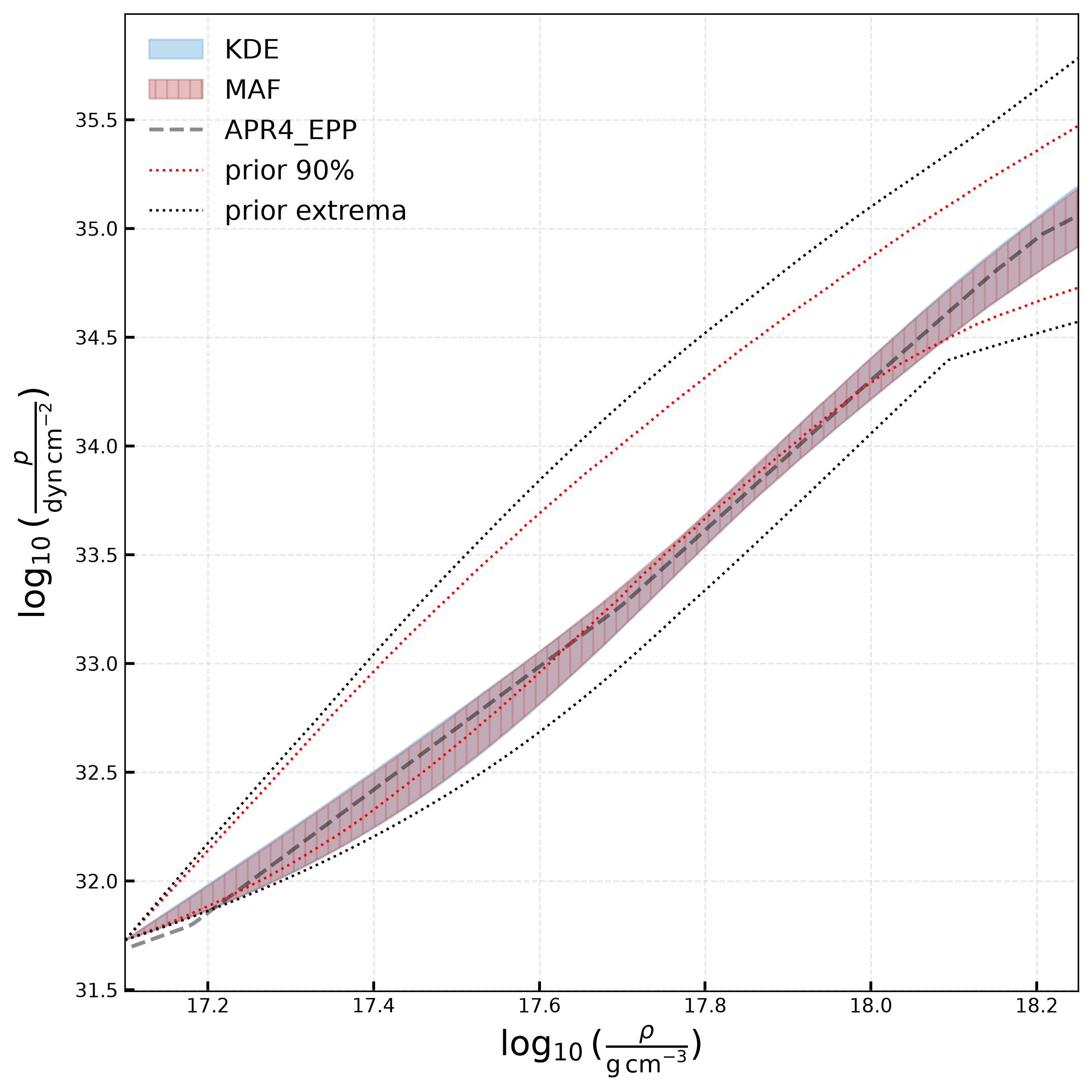}
\includegraphics[width=0.48\textwidth]{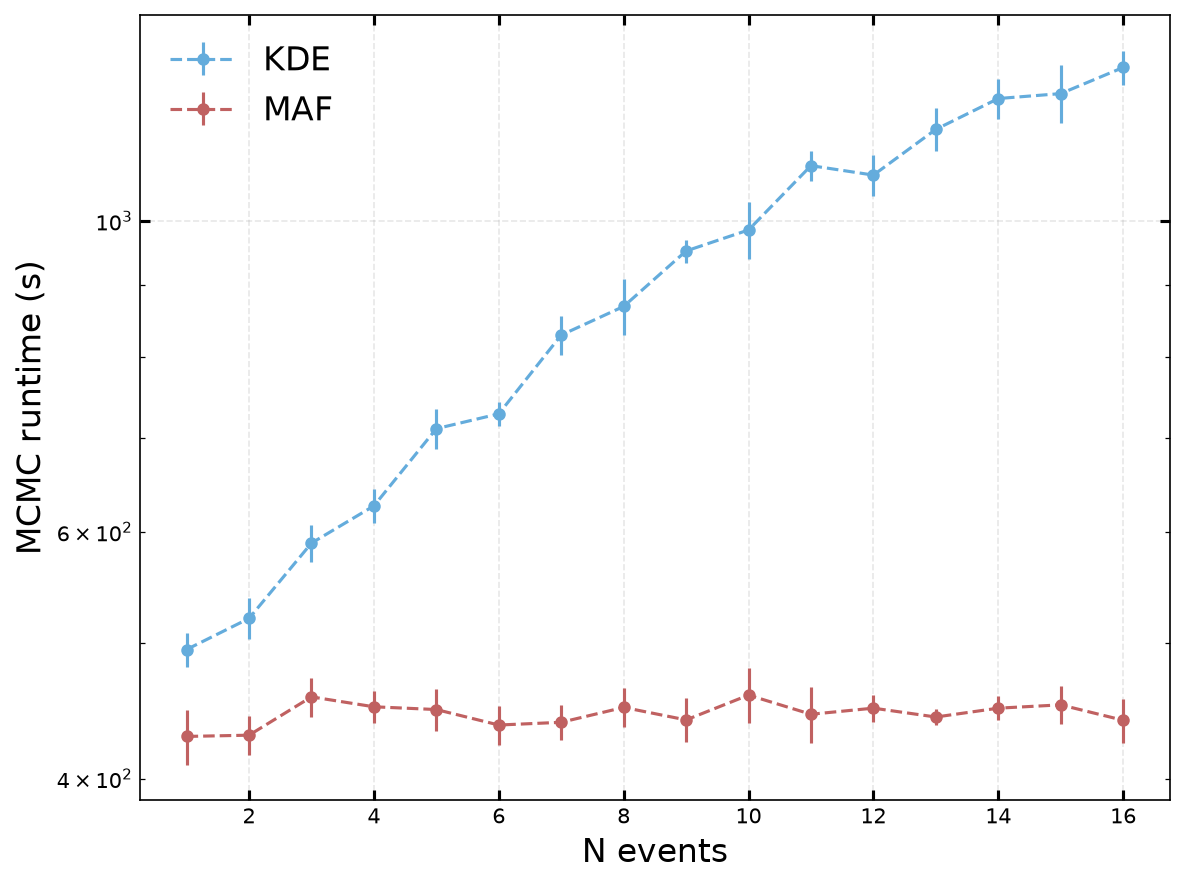}
\caption{Top: EoS constraints in pressure-density space obtained from the KDE- and MAF-based variants of \texttt{GWXtreme} applied to a joint analysis of 16 simulated GW BNS events. Bottom: Comparison of runtimes for parameterized EoS inference runs with the KDE and MAF. Error bars were computed by taking the standard deviation of the runtimes for 5 independent sampling trials.}
\label{fig:mock EoS constraint}
\end{figure}

The top panel of Figure \ref{fig:mock EoS constraint} shows the EoS constraints recovered by each density approximation method under a spectral decomposition parameterization of the EoS. Notably, the two methods produce indistinguishable constraints, again demonstrating the compatibility between both versions of \texttt{GWXtreme}. The bottom panel shows the runtime of the MCMC sampler as a function of the number of included events. We find that the runtime for the flow-based algorithm is largely independent of the number of events at this scale, which can be explained by the fact that the density evaluations using flows, taking $O(0.1 \text{ ms})$ per model for a typical evidence integration, constitute a much smaller proportion of the sampling time, at $O(\text{minutes})$. The total sampling time in this case is dominated by the costs for other operations performed at each sampling step, which include constructing the EoS for a given $\vec{\gamma}$ and computing quantities related to the $\vec{\gamma}$ hyperprior (Equation~\ref{eq:gamma prior}) such as the maximum mass and central pressure predicted by the EoS. These computations are done using \texttt{lalsimulation}~\cite{lalsuite}. We note that while in theory the cost for sampling runs with the flow-based algorithm should still scale linearly with the number of events analyzed, we do not see that trend appear yet in Figure~\ref{fig:mock EoS constraint} due to the stochastic nature of the sampler; such a scaling would be more obvious over a larger number of included events. By contrast, the KDE-method runtimes are dominated by the slower density evaluation, taking $O(100 \text{ ms})$, and grow linearly with event count at a much faster rate than the flow-based method. This again demonstrates the primary motivation for this work, as the flow-based approach scales more favorably over an increasing number of events, making it a more viable candidate for large-scale multi-messenger EoS inference than the KDE-based method. Corner plots for the recovered spectral indices and $\Lambda$-histograms from these sampler runs are shown in Appendix \ref{app: gammas}.

\subsection{Multi-messenger Results}
\label{subsec:multi messenger results}
We now report our inference results on real multi-messenger data, including the GW BNS events GW170817 \cite{collaboration_gw170817_2018} and GW190425 \cite{collaboration_gw190425_2020}, and NICER X-ray pulsar  observations PSR J0030+0451 \cite{miller_psr_2019}, PSR J0437-4715 \cite{miller_radius_2026}, and PSR J0740+6620 \cite{miller_radius_2021}.

\begin{figure*}
\centering
\includegraphics[width=0.96\textwidth]{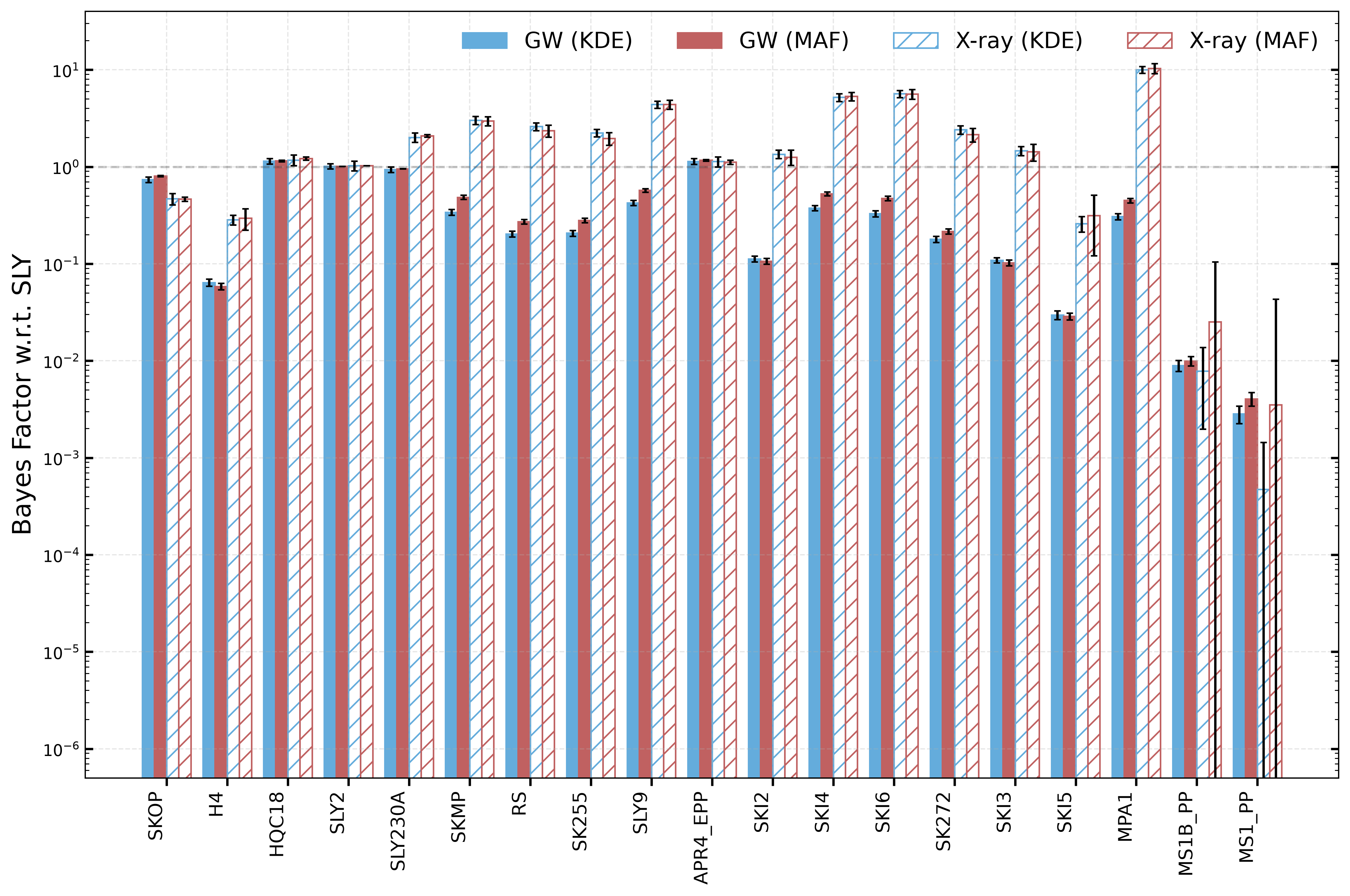}
\includegraphics[width=0.96\textwidth]{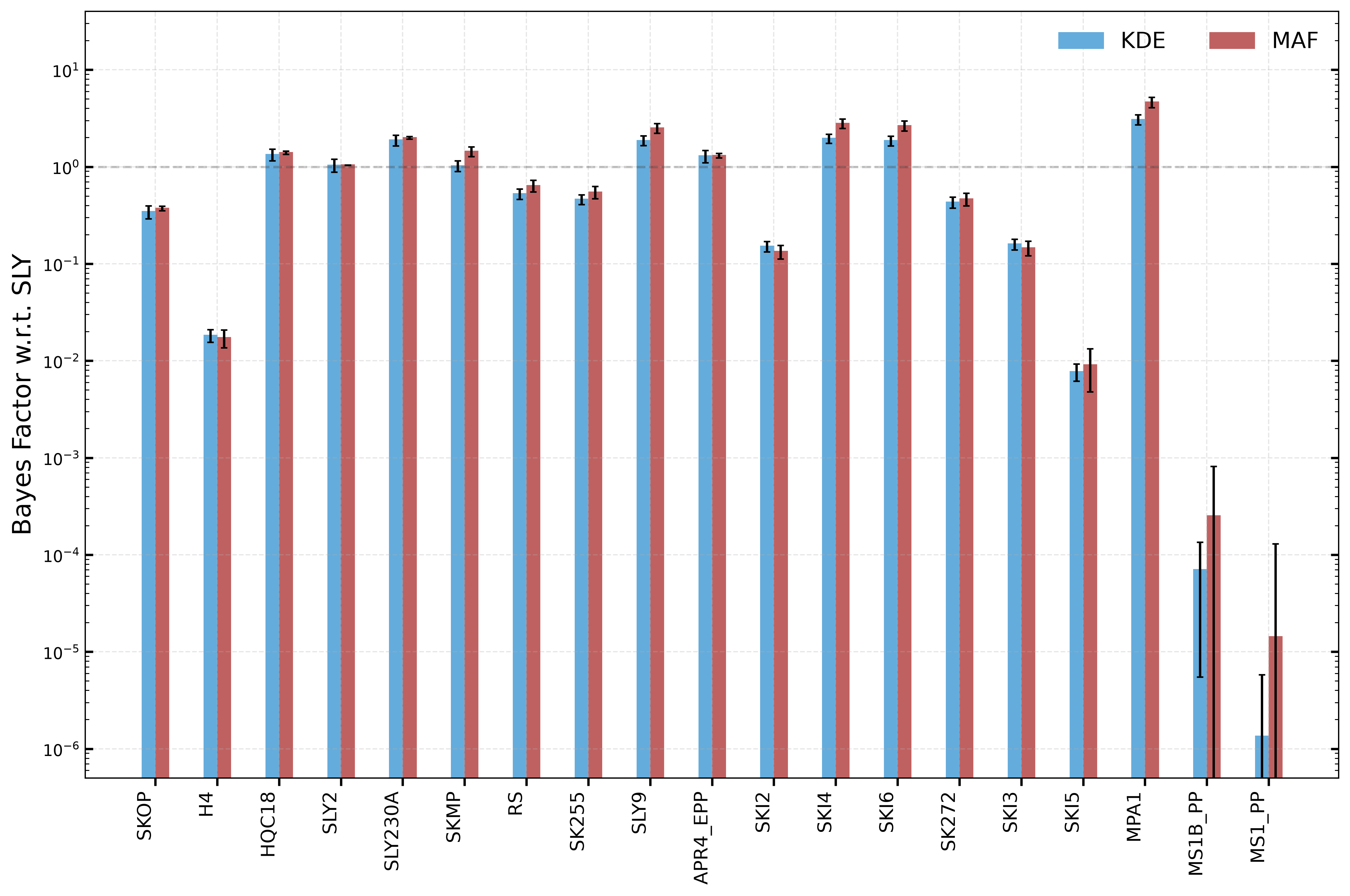}
\caption{Bayes Factors (BFs) obtained from the KDE-based and MAF-based variants of \texttt{GWXtreme}. Top: BFs inferred from GW170817 and GW190425 (filled) and PSR J0030+0451, PSR J0437-4715, and PSR J0740+6620 (patterned). Bottom: BFs from the combined multi-messenger data set.}
\label{fig:real event BFs}
\end{figure*}

In Figure~\ref{fig:real event BFs} we present EoS model selection results for the KDE- and MAF-based algorithms. We show Bayes factors obtained for GW and X-ray inferences separately, and for the combined multi-messenger inference. Error bars were computed in a similar manner as previously detailed. We find agreement between the methods for all EoS across independent GW- and X-ray-based Bayes factors within twice the width of the error bars. We further find that all BFs computed on the joint multi-messenger data set agree, demonstrating the compatibility between the NF and KDE. Further, the flow-based algorithm was $\approx 9$ times faster than the KDE, in agreement with our findings from the simulated data inference (\S \ref{subsec:simulated results}). 

\begin{figure}
\centering
\includegraphics[width=0.48\textwidth]{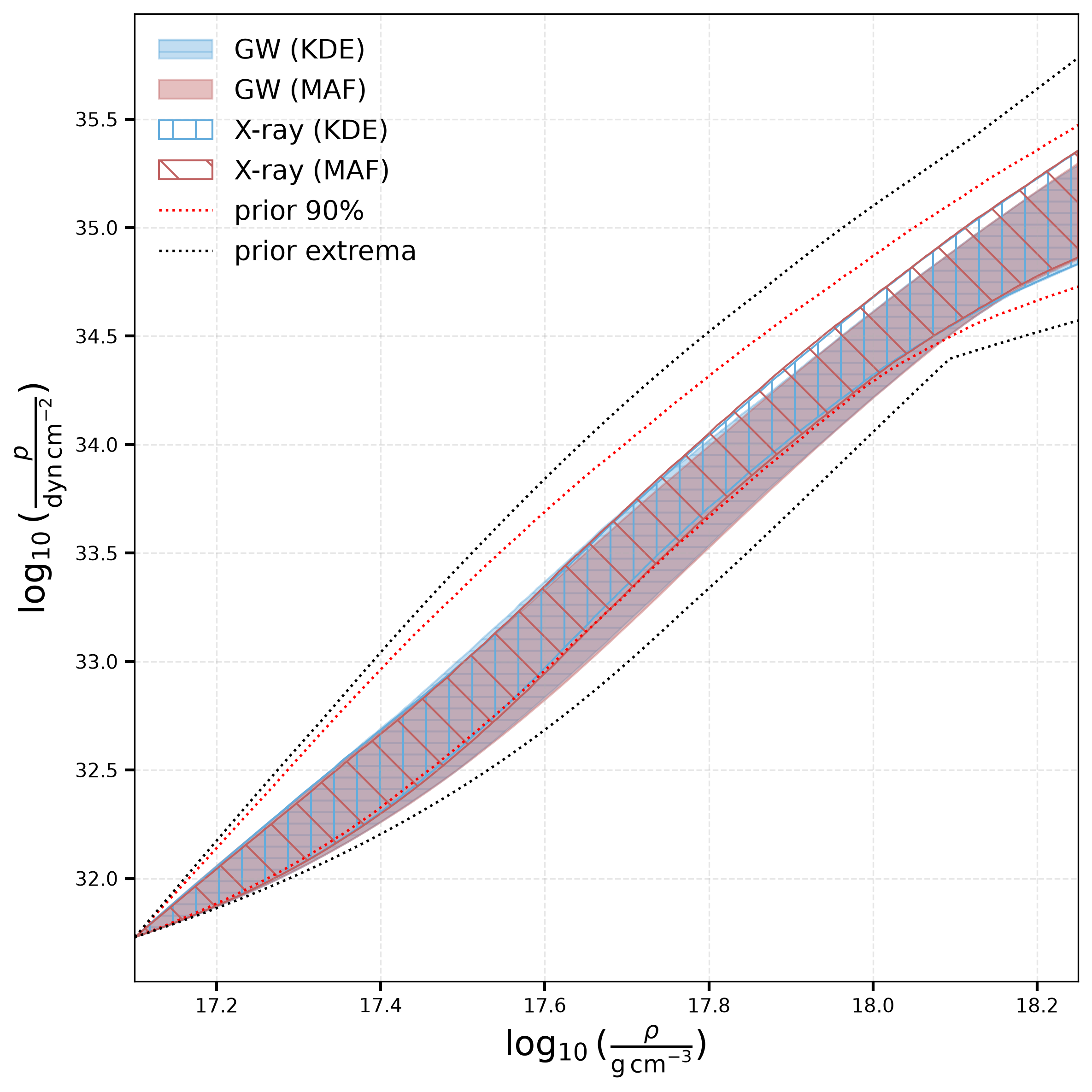}
\includegraphics[width=0.48\textwidth]{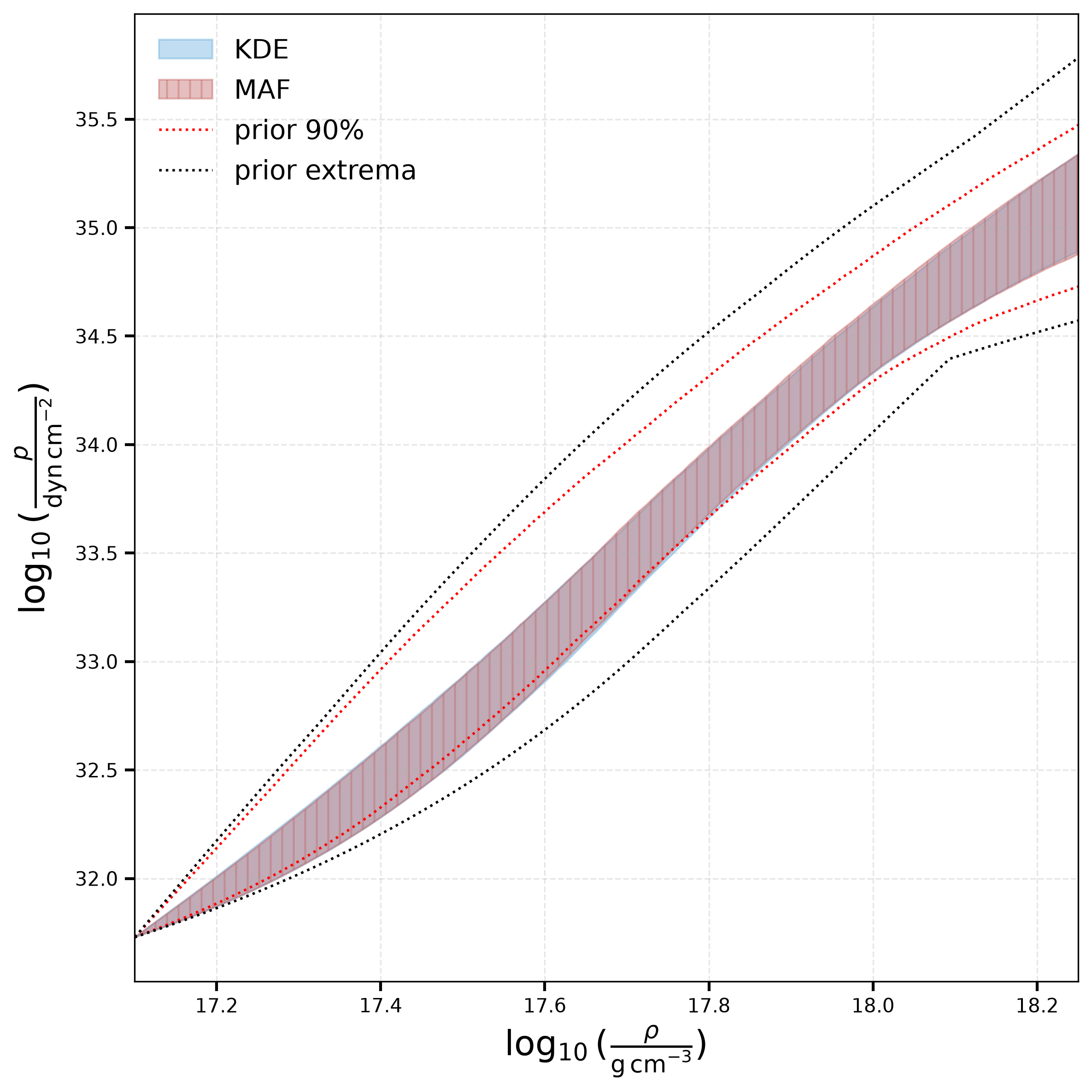}
\caption{EoS constraints in pressure-density space obtained from the KDE- and MAF-based variants of \texttt{GWXtreme}. Top: Constraints inferred from GW170817 and GW190425 (filled) and PSR J0030+0451, PSR J0437-4715, and PSR J0740+6620 (patterned). Bottom: Constraints from the combined multi-messenger data set.}
\label{fig:real event constraints}
\end{figure}

We present the EoS constraints from the independent modalities and the multi-messenger dataset produced by both algorithms in Figure~\ref{fig:real event constraints}, where we again find indistinguishable constraints obtained by each method. We note that both the KDE- and MAF-based algorithms infer softer EoS when applied exclusively to GW data versus X-ray or multi-messenger data, which is in agreement with \cite{Tamal2026}. This is due to the fact that our analysis only consists of two GW observations, so the GW-based inference is dominated by the loudest of the two events; in this case, GW170817 had the higher signal-to-noise ratio of 32.4 compared to 12.9 for GW190425. Furthermore, GW170817 consisted of a lower mass system than GW190425 and produced a higher upper bound on the combined dimensionless deformability ($\tilde{\Lambda} \leq 800$ for GW170817 and $\tilde{\Lambda}\leq 600$ under a low-spin prior), so it largely ruled out a stiff EoS. The joint analysis upon both GW events therefore strongly favors softer EoS, as evident in Figure~\ref{fig:real event constraints}. 


\section{Discussion}
\label{sec:discussion}

\begin{figure}[h]
\centering
\includegraphics[width=0.45\textwidth]{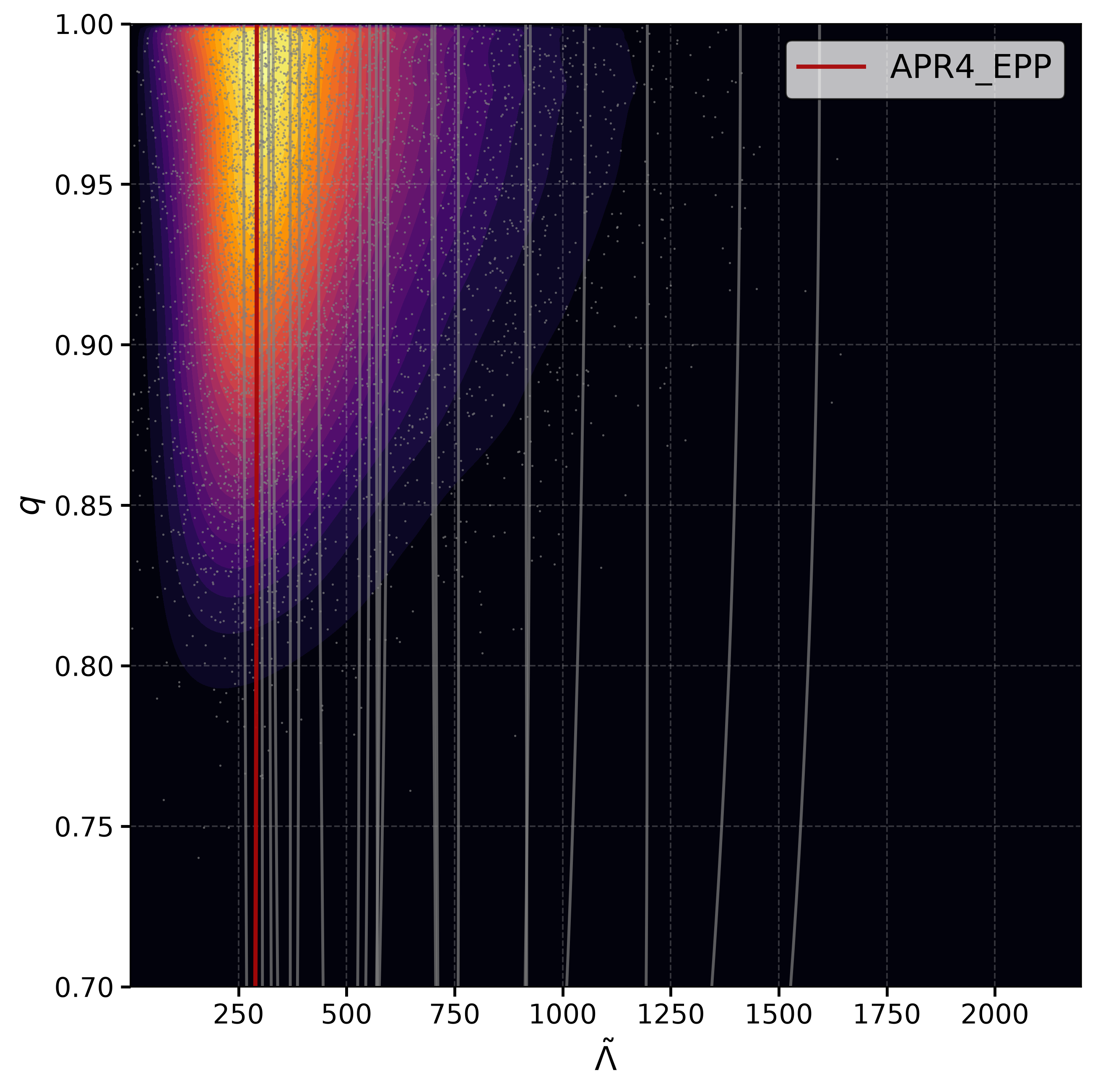}
\caption{Lines in the $(\tilde{\Lambda}, q)$ data space of GW170817 for all EoS used in this analysis, with the fiducial EoS APR4\_EPP for simulated-event inference highlighted in red. We show a subset of the $(\tilde{\Lambda}, q)$ PE samples and the probability density produced by a normalizing flow trained on this data. }
\label{fig:many eos paths}
\end{figure}

While Bayes factors are similar across all tests, there are some high relative errors between the density evaluation methods from the simulated GW analysis as reported in Appendix \ref{app: BFs}. In particular, we note that many of the highest relative errors come from Bayes factors with EoS that lie far outside the mode of the $(q,\tilde{\Lambda})$ or $(M, R)$ PE distribution, such as SKI5 and MS1\_PP. This is in contrast to the fiducial APR4\_EPP, which traverses through higher probability density regions of the parameter space and thus accumulates far greater evidence. An example of these EoS overlaid on the GW170817 MAF density is shown in Figure \ref{fig:many eos paths}. It is known that both NFs and KDE struggle with accurately mapping lower probability density regions like those explored by many of the tabulated EoS \cite{colloms_exploring_2025}, so we do not pay especially close attention to these specific discrepancies. More advanced NF training techniques like annealing can be used to get better accuracy in distribution tails \cite{wang_mitigating_2025}, but this remains outside the scope of this project.

We note that deriving the approximate hierarchical likelihood for inference on GW data (Equation~\ref{eq:simple likelihood gw}) required that the PE data used in the analysis was obtained with a prior that is uniform in the tidal parameters $\tilde{\Lambda}$ and $\delta \tilde{\Lambda}$. As discussed in \cite{ghosh_rapid_2021}, this choice of prior results in nonzero support for unphysical negative values of the component tidal deformabilities $\Lambda_1$ and $\Lambda_2$, which restricts our choice of waveform for the PE runs to \textsc{TaylorF2}. However, upgrades to the \texttt{GWXtreme} algorithm are underway \cite{Joseph2026} that will allow for a likelihood parameterized in terms of $\Lambda_1$ and $\Lambda_2$ directly, thereby making the algorithm applicable to PE data obtained with a more conventional prior uniform in $\Lambda_1$ and $\Lambda_2$ and with better waveform models such as \textsc{PhenomPv2\_NRTidal}. We note that for analyses with a flow-based algorithm, using the higher dimensional $(\Lambda_1, \Lambda_2, q)$ dataset may necessitate the use of more flexible composite transformations like splines \cite{durkan_neural_2019}, but a detailed study is left as a future endeavor.

We have shown that the normalizing-flow-fitted \texttt{GWXtreme} produces results consistent with that of the original KDE-based algorithm for both EoS model selection and inference on parameterized EoS in a fraction of the time. Further, the computational cost for the new NF-based variant when conducting joint inference runs is effectively independent of the number of events included in the analysis. This is a crucial result given the many orders of magnitude increase in binary neutron star coalescence detections expected from future ground-based gravitational wave observatories, as well as the increased number of X-ray-based mass-radius measurements of pulsars. The combination of these results situates our NF-based \texttt{GWXtreme} as a vital tool for rapid and extensive multi-messenger NS EoS inference.

\section*{Acknowledgments}

This material is based upon work supported by NSF's LIGO Laboratory which is a major facility fully funded by the National Science Foundation (NSF). This work was supported by NSF grant PHY-2513124. Computations were completed on the Mortimer HPC System at the University of Wisconsin Milwaukee (UWM), which was funded in part by the NSF Campus Cyberinfrastructure Award No.OAC-2126229 and UWM.

\section*{Code and Data Availability}
Our NF-based \texttt{GWXtreme} algorithm is publicly available at https://github.com/shaonghosh/GWXtreme, with documentation available at https://gwxtreme.readthedocs.io. The parameter estimation data for GW170817 and GW190425 used in this analysis were generated in \cite{ghosh_rapid_2021} and are available at the Zenodo repository \cite{ghosh_dataset_2021}. Data used for the GW-injection-set inference was generated in \cite{ray_rapid_2023}. The X-ray parameter estimation samples were generated by the NICER collaboration and are publicly available at the Zenodo repositories \cite{miller_nicer_2019,choudhury_reproduction_2024,salmi_data_2024}.

\newpage
\appsection[app:tidal-params]{Tidal parameters}\label{app:tidal-params}
For a neutron star with mass $m$, the tidal deformability $\lambda$ is given by 

\begin{equation}
    \lambda = \frac{2}{3G}k_2(m)r^5
\end{equation}
where $k_2$ is the quadrupolar Love number of the matter \cite{flanagan_constraining_2008}. The love numbers are measures of how easily a neutron star deforms when in the presence of an external tidal force field, with a larger $k$ corresponding to a larger deformation. With $\lambda$ one can construct the dimensionless tidal deformability $\Lambda$,

\begin{equation}
    \Lambda = \lambda G \left(\frac{c^2}{Gm}\right)^5.
\end{equation}

With both component masses $m_1,m_2$ available, along with their deformabilities $\Lambda_1,\Lambda_2$, the reduced tidal deformability $\tilde{\Lambda}$ is given by
\begin{equation}
\label{eq:lambda tilde}
\begin{aligned}
    \tilde{\Lambda} &= \frac{8}{13}\Bigl[ (1+7\eta-31\eta^2)(\Lambda_1+\Lambda_2) \\
    &\quad + \sqrt{1-4\eta}(1+9\eta-11\eta^2)(\Lambda_1-\Lambda_2)\Bigr]
\end{aligned}
\end{equation}
in which $\eta$ is the symmetric mass ratio 
\begin{equation}
\label{eq:eta}
    \eta = \frac{m_1m_2}{(m_1+m_2)^2}.
\end{equation}
Similarly, the auxiliary tidal parameter is given by

\begin{equation}
\begin{aligned}
    \delta \tilde{\Lambda} &= \frac{1}{2} \Bigl[ 
    \sqrt{1-4\eta} \left(1-\frac{13272}{1319}\eta + \frac{8944}{1319}\eta^2\right)  
    (\Lambda_1 + \Lambda_2) \\
    &\quad + \left( 1 - \frac{15910}{1319}\eta + \frac{32850}{1319} \eta^2 + \frac{3380}{1319}\eta^3   \right) (\Lambda_1-\Lambda_2)
    \Bigr].
\end{aligned}
\end{equation}
Equations \ref{eq:lambda tilde} and \ref{eq:eta} assume $m_1>m_2$. The deformability $\tilde{\Lambda}$ enters the waveform at 5th Post-Newtonian (PN) order, whereas the auxiliary parameter $\delta\tilde{\Lambda}$ enters at 6th PN order, hence $\tilde{\Lambda}$ is the dominant higher order correction and we therefore ignore $\delta\tilde{\Lambda}$ in our calculations. Note that even at 6th PN order, the parameter $\tilde{\Lambda}$ dominates over $\delta \tilde{\Lambda}$. For a detailed derivation of these parameters and PN formalism, see \cite{wade_systematic_2014}.

The chirp mass $\mathcal{M}$ is the specific combination of the component masses that appears in the frequency evolution of a Newtonian binary inspiral,

\begin{equation}
    \mathcal{M} = \frac{(m_1m_2)^{3/5}}{(m_1+m_2)^{1/5}}.
\end{equation}

\appsection{Bayes Factors}
\label{app: BFs}
In Table \ref{tab:bf_combined} we report the Bayes factors and their uncertainties as described in \S \ref{sec:Results}. 

\begin{table*}[t]
\centering
\caption{Bayes factors (relative to SLY) from Normalizing Flow (NF) and Kernel Density Estimation (KDE) algorithms, computed separately for the 16 mock GW BNS events and the real multi-messenger dataset. Relative error is defined as (NF $-$ KDE)/KDE. For our real-event inference, we exclude EoS with predicted maximum NS masses $< 1.97 \text{ M}_{\odot}$. This requirement matches our prior constraint for parameterized EoS inference, and is made necessary for EoS model selection when including events in the analysis whose PE distributions are centered on masses exceeding that of the maximum predicted value for the EoS.}
\label{tab:bf_combined}
\begin{tabular*}{\textwidth}{@{\extracolsep{\fill}} l ccc ccc}
\toprule
& \multicolumn{3}{c}{Mock GW Data} & \multicolumn{3}{c}{Multi-messenger Data}  \\
\cmidrule(lr){2-4} \cmidrule(lr){5-7}
EoS & NF & KDE & Rel.\ Err. & NF & KDE & Rel.\ Err. \\
\midrule
BHF\_BBB2 & $1.57 \times 10^{1}$ & $1.89 \times 10^{1}$ & $2 \times 10^{-1}$ & - & - & - \\
KDE0V     & 4.64 & 5.71 & $2 \times 10^{-1}$ & - & - & - \\
KDE0V1    & 8.04 & $1.08 \times 10^{1}$ & $3 \times 10^{-1}$ & $2.34 \times 10^{-1}$ & $2.29 \times 10^{-1}$ & $2 \times 10^{-2}$ \\
SKOP      & $7.61 \times 10^{-3}$ & $7.38 \times 10^{-3}$ & $3 \times 10^{-2}$ & $3.59 \times 10^{-1}$ & $3.36 \times 10^{-1}$ & $7 \times 10^{-2}$ \\
H4        & $4.60 \times 10^{-29}$ & $1.51 \times 10^{-86}$ & $3 \times 10^{57}$ & $1.09 \times 10^{-2}$ & $1.42 \times 10^{-2}$ & $2 \times 10^{-1}$ \\
HQC18     & $1.42 \times 10^{1}$ & $2.07 \times 10^{1}$ & $3 \times 10^{-1}$ & 1.57 & 1.62 & $3 \times 10^{-2}$ \\
SLY2      & 1.26 & 1.27 & $5 \times 10^{-3}$ & 1.05 & 1.05 & $4 \times 10^{-3}$ \\
SLY230A   & $4.94 \times 10^{-1}$ & $4.72 \times 10^{-1}$ & $5 \times 10^{-2}$ & 1.73 & 1.65 & $5 \times 10^{-2}$ \\
SKMP      & $5.48 \times 10^{-8}$ & $1.28 \times 10^{-8}$ & 3 & $8.79 \times 10^{-1}$ & $7.32 \times 10^{-1}$ & $2 \times 10^{-1}$ \\
RS        & $1.19 \times 10^{-14}$ & $1.33 \times 10^{-24}$ & $9 \times 10^{9}$ & $3.24 \times 10^{-1}$ & $3.31 \times 10^{-1}$ & $2 \times 10^{-2}$ \\
SK255     & $2.47 \times 10^{-14}$ & $1.59 \times 10^{-23}$ & $2 \times 10^{9}$ & $2.58 \times 10^{-1}$ & $2.68 \times 10^{-1}$ & $4 \times 10^{-2}$ \\
SLY9      & $5.18 \times 10^{-6}$ & $5.66 \times 10^{-6}$ & $8 \times 10^{-2}$ & 1.46 & 1.21 & $2 \times 10^{-1}$ \\
APR4\_EPP & $1.79 \times 10^{1}$ & $2.44 \times 10^{1}$ & $3 \times 10^{-1}$ & 1.36 & 1.43 & $5 \times 10^{-2}$ \\
SKI2      & $1.24 \times 10^{-24}$ & $1.17 \times 10^{-61}$ & $1 \times 10^{37}$ & $5.47 \times 10^{-2}$ & $7.32 \times 10^{-2}$ & $3 \times 10^{-1}$ \\
SKI4      & $7.38 \times 10^{-7}$ & $5.12 \times 10^{-7}$ & $4 \times 10^{-1}$ & 1.57 & 1.26 & $2 \times 10^{-1}$ \\
SKI6      & $5.59 \times 10^{-8}$ & $1.04 \times 10^{-8}$ & 4 & 1.41 & 1.17 & $2 \times 10^{-1}$ \\
SK272     & $6.71 \times 10^{-17}$ & $3.57 \times 10^{-32}$ & $2 \times 10^{15}$ & $2.01 \times 10^{-1}$ & $2.26 \times 10^{-1}$ & $1 \times 10^{-1}$ \\
SKI3      & $1.83 \times 10^{-24}$ & $4.67 \times 10^{-62}$ & $4 \times 10^{37}$ & $6.18 \times 10^{-2}$ & $8.04 \times 10^{-2}$ & $2 \times 10^{-1}$ \\
SKI5      & $2.16 \times 10^{-36}$ & $6.22 \times 10^{-121}$ & $3 \times 10^{84}$ & $3.49 \times 10^{-3}$ & $4.10 \times 10^{-3}$ & $1 \times 10^{-1}$ \\
MPA1      & $3.47 \times 10^{-8}$ & $3.84 \times 10^{-9}$ & 8 & 2.64 & 2.13 & $2 \times 10^{-1}$ \\
MS1B\_PP  & $4.66 \times 10^{-41}$ & $5.60 \times 10^{-159}$ & $8 \times 10^{117}$ & $1.38 \times 10^{-4}$ & $6.71 \times 10^{-5}$ & 1 \\
MS1\_PP   & $2.34 \times 10^{-47}$ & $7.77 \times 10^{-201}$ & $3 \times 10^{153}$ & $6.21 \times 10^{-6}$ & $1.81 \times 10^{-6}$ & 2 \\

\bottomrule
\end{tabular*}
\end{table*}

\begin{figure*}[h]
\centering
\begin{subfigure}{0.49\textwidth}
    \centering
    \includegraphics[width=\linewidth]{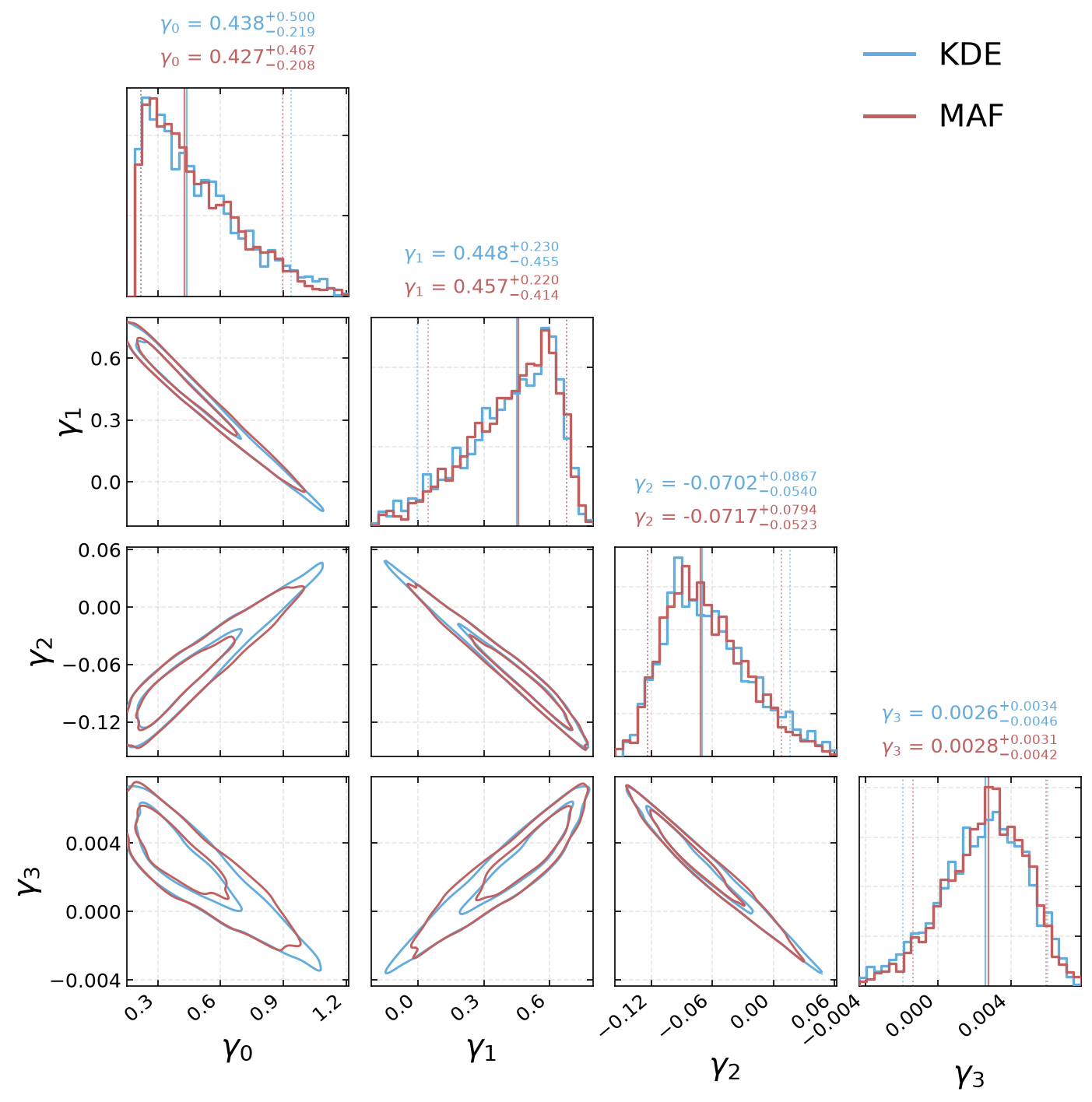}
\end{subfigure}
\hfill
\begin{subfigure}{0.49\textwidth}
    \centering
    \includegraphics[width=\linewidth]{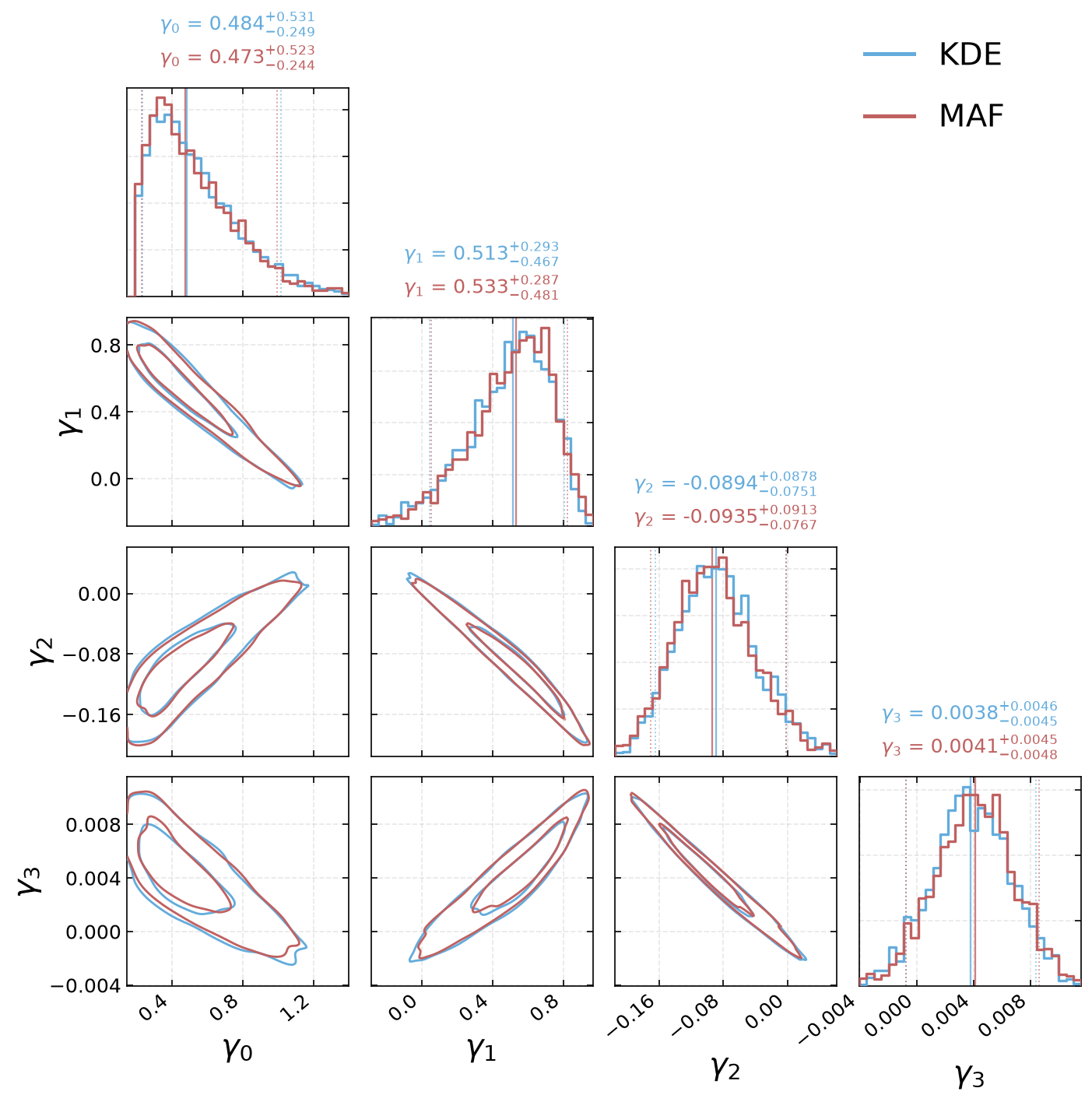}
\end{subfigure}

\caption{Spectral indices $\vec{\gamma}$ recovered from sampling runs with the KDE- and MAF-based variants of \texttt{GWXtreme}. Histograms are shown with the median value and 90\% credible intervals. Left: Indices from simulated GW data analysis with APR4\_EPP as the injected equation of state. Right: Indices from the multi-messenger analysis using GW170817, GW190425, PSR J0030+0451, PSR J0437-4715, and PSR J0740+6620 data.}
\label{fig:indices}
\end{figure*}

\begin{figure*}[h]
\centering
\begin{subfigure}{0.49\textwidth}
    \centering
    \includegraphics[width=\linewidth]{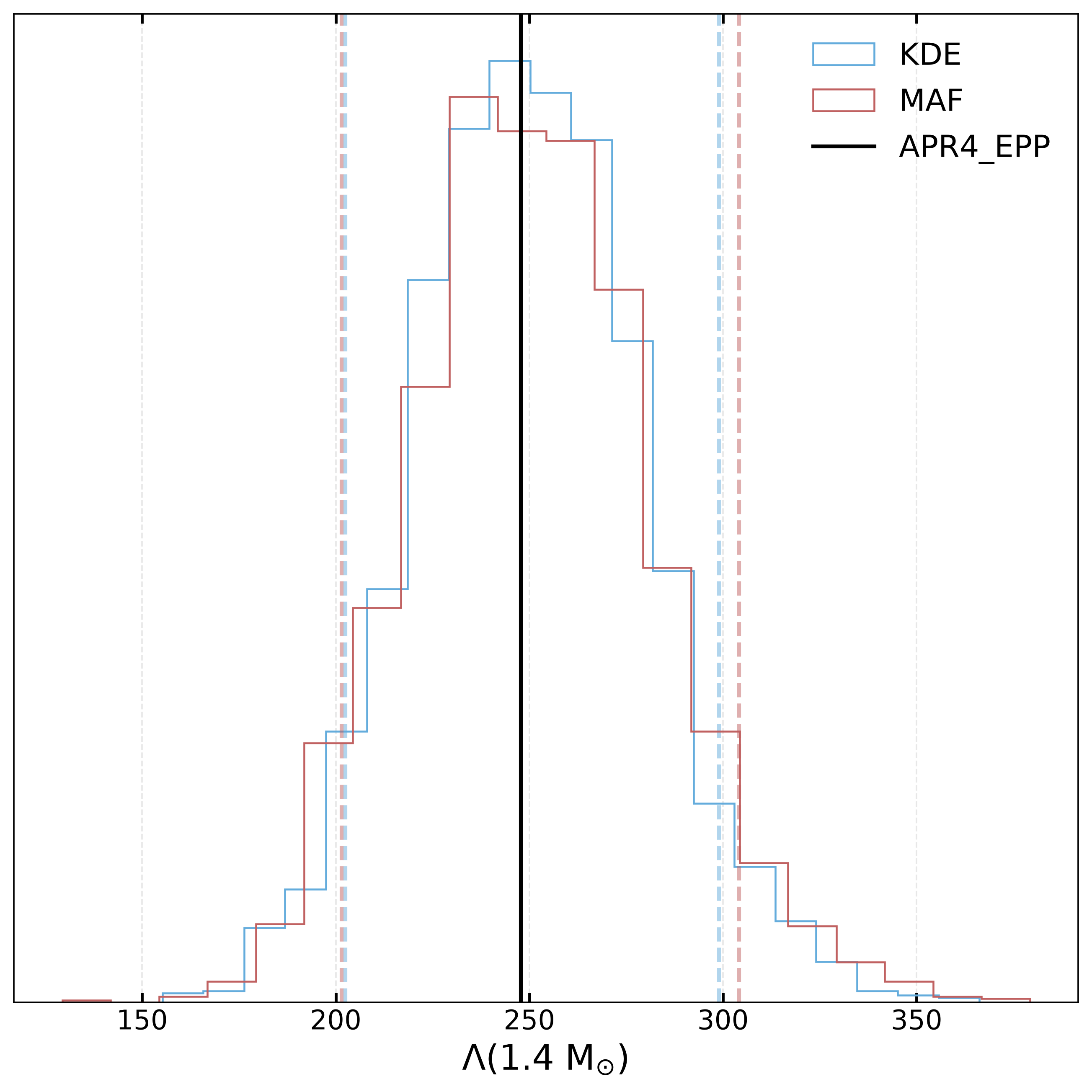}
\end{subfigure}
\hfill
\begin{subfigure}{0.49\textwidth}
    \centering
    \includegraphics[width=\linewidth]{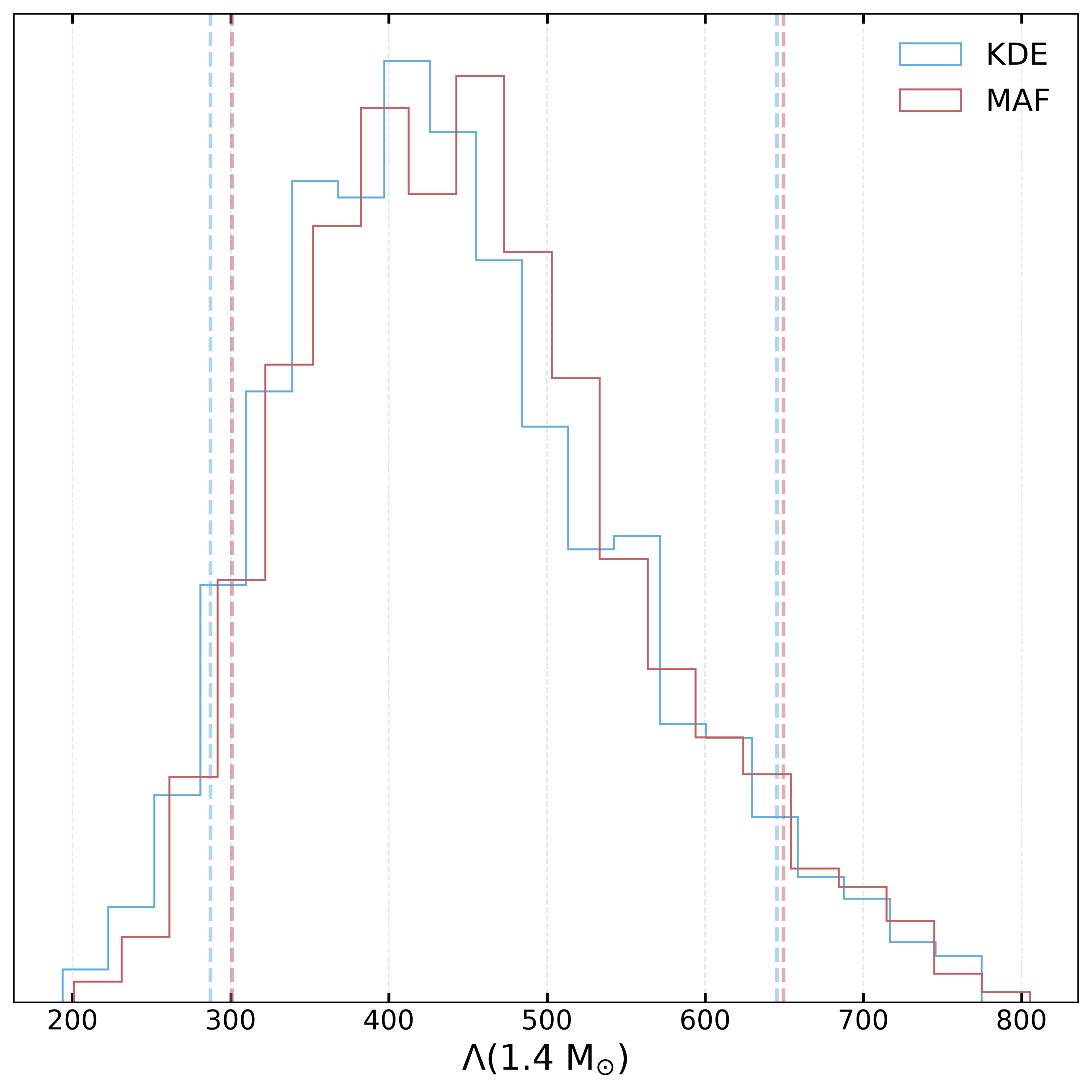}
\end{subfigure}

\caption{Tidal deformability for a $1.4 \text{ M}_{\odot}$ neutron star recovered by a spectrally decomposed equation of state (EoS) with indices reported in Figure~\ref{fig:indices}. Histograms are shown with 90\% credible intervals. Left: Deformability recovered from the simulated GW data analysis, with the value predicted by the fiducial APR4\_EPP EoS shown in black. Right: Deformability recovered from the multi-messenger analysis using GW170817, GW190425, PSR J0030+0451, PSR J0437-4715, and PSR J0740+6620 data.}
\label{fig:lambdas}
\end{figure*}

\appsection{Sampler Distributions}
\label{app: gammas}
Figures \ref{fig:indices} and \ref{fig:lambdas} show the recovered posteriors of EoS spectral indices and the $\Lambda(m=1.4 \text{ M}_{\odot})$ histograms computed from these posteriors as detailed in \S \ref{sec:Results}. We note the excellent agreement between the KDE- and NF-based algorithms for each result.

\appsection{Inference Results Using a Broad Prior PE Dataset for GW170817}
\label{app: broad prior results}

\begin{figure*}
\centering
\includegraphics[width=0.96\textwidth]{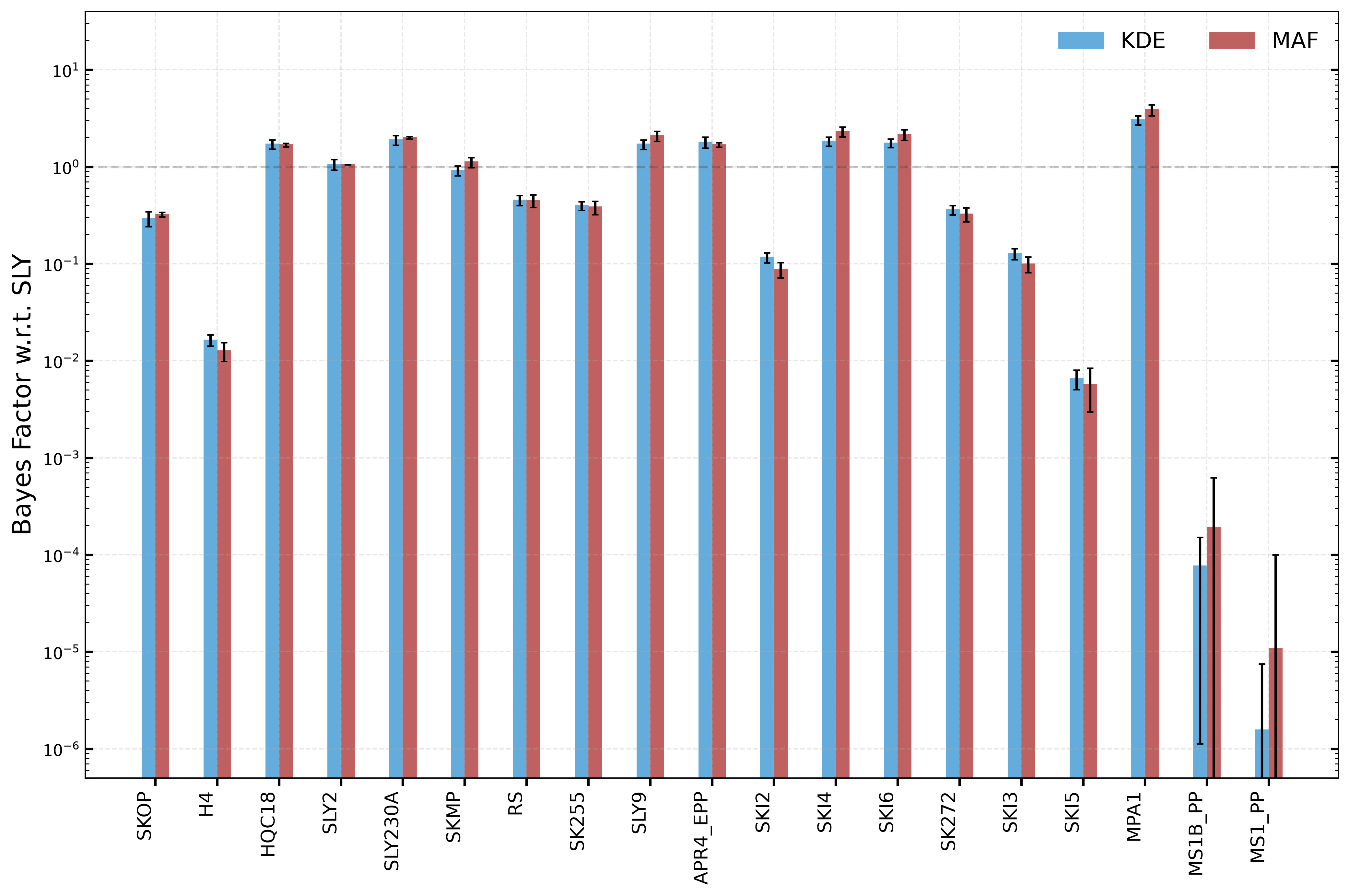}
\caption{Bayes Factors (BFs) obtained from the KDE-based and MAF-based variants of \texttt{GWXtreme} on a combined inference using GW170817, GW190425, PSR J0030+0451, PSR J0437-4715, and PSR J0740+6620 data. Here, the broad mass and spin prior PE data is used for both GW170817 and GW190425.}
\label{fig:real event BFs broad prior}
\end{figure*}

\begin{figure*}[h]
\centering
\begin{subfigure}{0.49\textwidth}
    \centering
    \includegraphics[width=\linewidth]{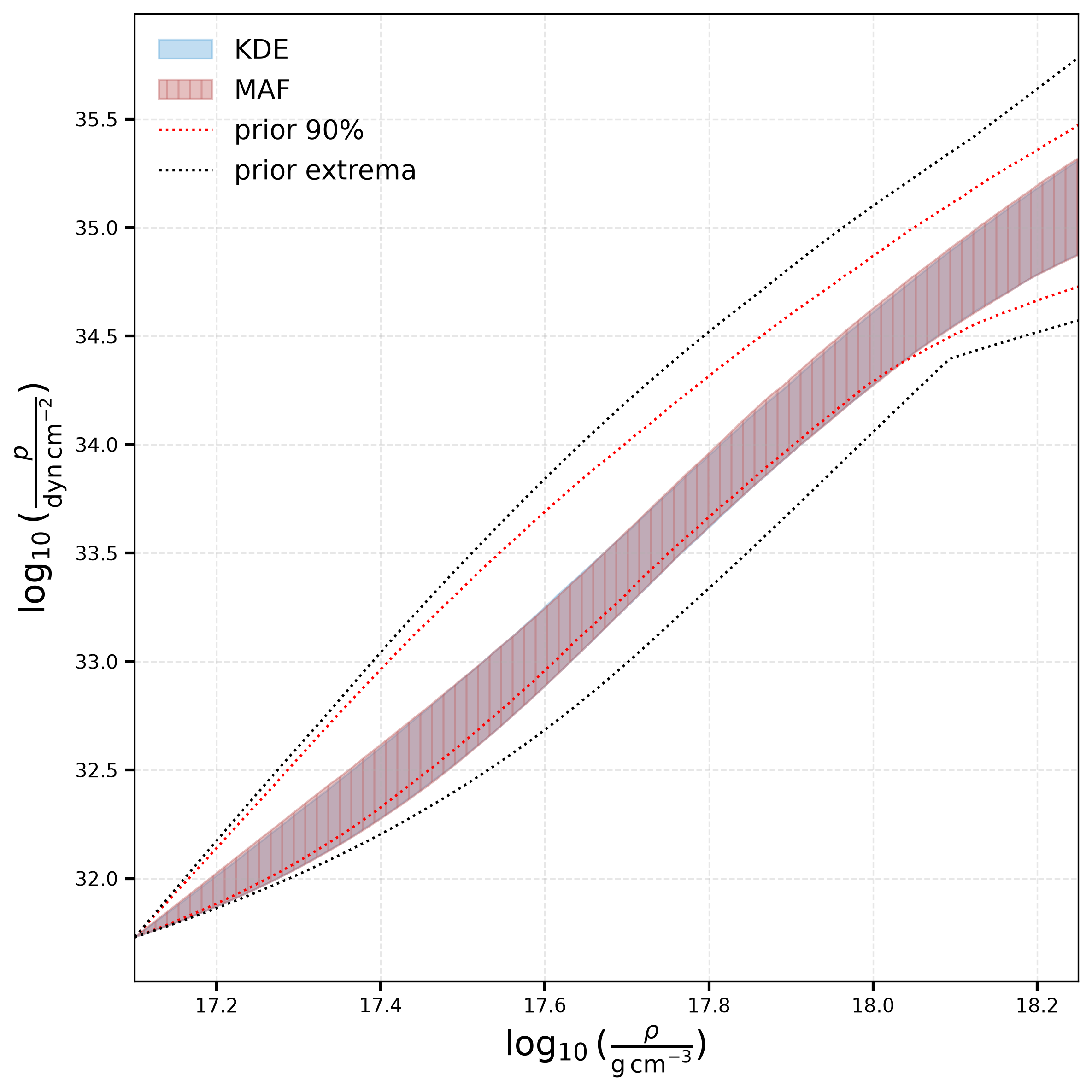}
\end{subfigure}
\hfill
\begin{subfigure}{0.49\textwidth}
    \centering
    \includegraphics[width=\linewidth]{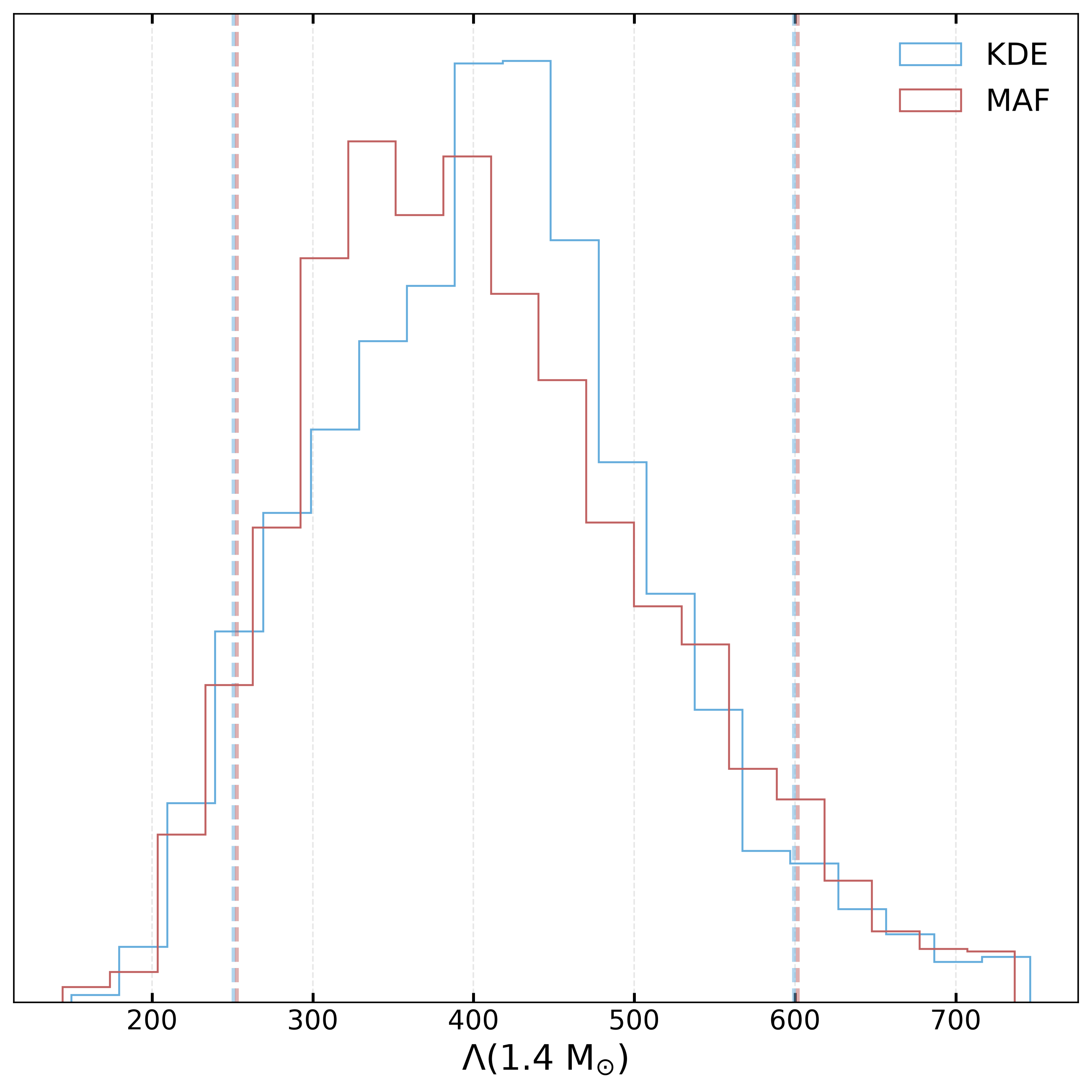}
\end{subfigure}

\caption{Left: EoS constraints in pressure-density space obtained
from applying the KDE- and MAF-based variants of GWXtreme to a joint inference on GW170817, GW190425, PSR J0030+0451, PSR J0437-4715, and PSR
J0740+6620 data. Right: Tidal deformability for a $1.4 \text{ M}_{\odot}$ neutron star recovered from the multi-messenger analysis. Here, the broad mass and spin prior PE data is used for both GW170817 and GW190425.}
\label{fig:real event constraints and lambdas broad prior}
\end{figure*}

Figures \ref{fig:real event BFs broad prior} and \ref{fig:real event constraints and lambdas broad prior} show a reproduction of the multi-messenger EoS inference results discussed in Section~\ref{subsec:multi messenger results} where the PE sample data for both GW170817 and GW190425 are now obtained using a broad prior on component NS masses and spins.

\clearpage

\bibliography{references_shortened}

\begin{thebibliography}{68}%
\makeatletter
\providecommand \@ifxundefined [1]{%
 \@ifx{#1\undefined}
}%
\providecommand \@ifnum [1]{%
 \ifnum #1\expandafter \@firstoftwo
 \else \expandafter \@secondoftwo
 \fi
}%
\providecommand \@ifx [1]{%
 \ifx #1\expandafter \@firstoftwo
 \else \expandafter \@secondoftwo
 \fi
}%
\providecommand \natexlab [1]{#1}%
\providecommand \enquote  [1]{``#1''}%
\providecommand \bibnamefont  [1]{#1}%
\providecommand \bibfnamefont [1]{#1}%
\providecommand \citenamefont [1]{#1}%
\providecommand \href@noop [0]{\@secondoftwo}%
\providecommand \href [0]{\begingroup \@sanitize@url \@href}%
\providecommand \@href[1]{\@@startlink{#1}\@@href}%
\providecommand \@@href[1]{\endgroup#1\@@endlink}%
\providecommand \@sanitize@url [0]{\catcode `\\12\catcode `\$12\catcode `\&12\catcode `\#12\catcode `\^12\catcode `\_12\catcode `\%12\relax}%
\providecommand \@@startlink[1]{}%
\providecommand \@@endlink[0]{}%
\providecommand \url  [0]{\begingroup\@sanitize@url \@url }%
\providecommand \@url [1]{\endgroup\@href {#1}{\urlprefix }}%
\providecommand \urlprefix  [0]{URL }%
\providecommand \Eprint [0]{\href }%
\providecommand \doibase [0]{https://doi.org/}%
\providecommand \selectlanguage [0]{\@gobble}%
\providecommand \bibinfo  [0]{\@secondoftwo}%
\providecommand \bibfield  [0]{\@secondoftwo}%
\providecommand \translation [1]{[#1]}%
\providecommand \BibitemOpen [0]{}%
\providecommand \bibitemStop [0]{}%
\providecommand \bibitemNoStop [0]{.\EOS\space}%
\providecommand \EOS [0]{\spacefactor3000\relax}%
\providecommand \BibitemShut  [1]{\csname bibitem#1\endcsname}%
\let\auto@bib@innerbib\@empty
\bibitem [{\citenamefont {Ghosh}\ \emph {et~al.}(2021{\natexlab{a}})\citenamefont {Ghosh}, \citenamefont {Liu}, \citenamefont {Creighton}, \citenamefont {Kastaun}, \citenamefont {Pratten},\ and\ \citenamefont {Hernandez}}]{ghosh_rapid_2021}%
  \BibitemOpen
  \bibfield  {author} {\bibinfo {author} {\bibfnamefont {S.}~\bibnamefont {Ghosh}}, \bibinfo {author} {\bibfnamefont {X.}~\bibnamefont {Liu}}, \bibinfo {author} {\bibfnamefont {J.}~\bibnamefont {Creighton}}, \bibinfo {author} {\bibfnamefont {W.}~\bibnamefont {Kastaun}}, \bibinfo {author} {\bibfnamefont {G.}~\bibnamefont {Pratten}},\ and\ \bibinfo {author} {\bibfnamefont {I.~M.}\ \bibnamefont {Hernandez}},\ }\bibfield  {title} {\bibinfo {title} {Rapid model comparison of equations of state from gravitational wave observation of binary neutron star coalescences},\ }\href {https://doi.org/10.1103/PhysRevD.104.083003} {\bibfield  {journal} {\bibinfo  {journal} {Physical Review D}\ }\textbf {\bibinfo {volume} {104}},\ \bibinfo {pages} {083003} (\bibinfo {year} {2021}{\natexlab{a}})},\ \bibinfo {note} {arXiv:2104.08681 [gr-qc]}\BibitemShut {NoStop}%
\bibitem [{\citenamefont {Ray}\ \emph {et~al.}(2023)\citenamefont {Ray}, \citenamefont {Camilo}, \citenamefont {Creighton}, \citenamefont {Ghosh},\ and\ \citenamefont {Morisaki}}]{ray_rapid_2023}%
  \BibitemOpen
  \bibfield  {author} {\bibinfo {author} {\bibfnamefont {A.}~\bibnamefont {Ray}}, \bibinfo {author} {\bibfnamefont {M.}~\bibnamefont {Camilo}}, \bibinfo {author} {\bibfnamefont {J.}~\bibnamefont {Creighton}}, \bibinfo {author} {\bibfnamefont {S.}~\bibnamefont {Ghosh}},\ and\ \bibinfo {author} {\bibfnamefont {S.}~\bibnamefont {Morisaki}},\ }\bibfield  {title} {\bibinfo {title} {Rapid {Hierarchical} {Inference} of {Neutron} {Star} {Equation} of {State} from multiple {Gravitational} {Wave} {Observations} of {Binary} {Neutron} {Star} {Coalescences}},\ }\href {https://doi.org/10.1103/PhysRevD.107.043035} {\bibfield  {journal} {\bibinfo  {journal} {Physical Review D}\ }\textbf {\bibinfo {volume} {107}},\ \bibinfo {pages} {043035} (\bibinfo {year} {2023})},\ \bibinfo {note} {arXiv:2211.06435 [gr-qc]}\BibitemShut {NoStop}%
\bibitem [{\citenamefont {RoyChowdhury}\ \emph {et~al.}(2026)\citenamefont {RoyChowdhury}, \citenamefont {Ray},\ and\ \citenamefont {Creighton}}]{Tamal2026}%
  \BibitemOpen
  \bibfield  {author} {\bibinfo {author} {\bibfnamefont {T.}~\bibnamefont {RoyChowdhury}}, \bibinfo {author} {\bibfnamefont {A.}~\bibnamefont {Ray}},\ and\ \bibinfo {author} {\bibfnamefont {J.}~\bibnamefont {Creighton}},\ }\bibfield  {title} {\bibinfo {title} {Rapid equation of state inference from multiprobe datasets}} (\bibinfo {year} {2026}),\ \bibinfo {note} {manuscript in preparation}\BibitemShut {NoStop}%
\bibitem [{\citenamefont {Özel}\ and\ \citenamefont {Freire}(2016)}]{ozel_masses_2016}%
  \BibitemOpen
  \bibfield  {author} {\bibinfo {author} {\bibfnamefont {F.}~\bibnamefont {Özel}}\ and\ \bibinfo {author} {\bibfnamefont {P.}~\bibnamefont {Freire}},\ }\bibfield  {title} {\bibinfo {title} {Masses, {Radii}, and the {Equation} of {State} of {Neutron} {Stars}},\ }\href {https://doi.org/10.1146/annurev-astro-081915-023322} {\bibfield  {journal} {\bibinfo  {journal} {Annual Review of Astronomy and Astrophysics}\ }\textbf {\bibinfo {volume} {54}},\ \bibinfo {pages} {401} (\bibinfo {year} {2016})}\BibitemShut {NoStop}%
\bibitem [{\citenamefont {Brown}\ \emph {et~al.}(2018)\citenamefont {Brown}, \citenamefont {Cumming}, \citenamefont {Fattoyev}, \citenamefont {Horowitz}, \citenamefont {Page},\ and\ \citenamefont {Reddy}}]{brown_rapid_2018}%
  \BibitemOpen
  \bibfield  {author} {\bibinfo {author} {\bibfnamefont {E.~F.}\ \bibnamefont {Brown}}, \bibinfo {author} {\bibfnamefont {A.}~\bibnamefont {Cumming}}, \bibinfo {author} {\bibfnamefont {F.~J.}\ \bibnamefont {Fattoyev}}, \bibinfo {author} {\bibfnamefont {C.}~\bibnamefont {Horowitz}}, \bibinfo {author} {\bibfnamefont {D.}~\bibnamefont {Page}},\ and\ \bibinfo {author} {\bibfnamefont {S.}~\bibnamefont {Reddy}},\ }\bibfield  {title} {\bibinfo {title} {Rapid {Neutrino} {Cooling} in the {Neutron} {Star} {MXB} 1659-29},\ }\href {https://doi.org/10.1103/PhysRevLett.120.182701} {\bibfield  {journal} {\bibinfo  {journal} {Physical Review Letters}\ }\textbf {\bibinfo {volume} {120}},\ \bibinfo {pages} {182701} (\bibinfo {year} {2018})}\BibitemShut {NoStop}%
\bibitem [{\citenamefont {Page}\ \emph {et~al.}(2011)\citenamefont {Page}, \citenamefont {Prakash}, \citenamefont {Lattimer},\ and\ \citenamefont {Steiner}}]{page_rapid_2011}%
  \BibitemOpen
  \bibfield  {author} {\bibinfo {author} {\bibfnamefont {D.}~\bibnamefont {Page}}, \bibinfo {author} {\bibfnamefont {M.}~\bibnamefont {Prakash}}, \bibinfo {author} {\bibfnamefont {J.~M.}\ \bibnamefont {Lattimer}},\ and\ \bibinfo {author} {\bibfnamefont {A.~W.}\ \bibnamefont {Steiner}},\ }\bibfield  {title} {\bibinfo {title} {Rapid {Cooling} of the {Neutron} {Star} in {Cassiopeia} {A} {Triggered} by {Neutron} {Superfluidity} in {Dense} {Matter}},\ }\href {https://doi.org/10.1103/PhysRevLett.106.081101} {\bibfield  {journal} {\bibinfo  {journal} {Physical Review Letters}\ }\textbf {\bibinfo {volume} {106}},\ \bibinfo {pages} {081101} (\bibinfo {year} {2011})},\ \bibinfo {note} {arXiv:1011.6142 [astro-ph.HE]}\BibitemShut {NoStop}%
\bibitem [{\citenamefont {Piekarewicz}(2026)}]{piekarewicz_relativistic_2026}%
  \BibitemOpen
  \bibfield  {author} {\bibinfo {author} {\bibfnamefont {J.}~\bibnamefont {Piekarewicz}},\ }\href {https://doi.org/10.48550/arXiv.2604.08286} {\bibinfo {title} {Relativistic mean-field models of neutron-rich matter}} (\bibinfo {year} {2026}),\ \bibinfo {note} {arXiv:2604.08286 [nucl-th] version: 1}\BibitemShut {NoStop}%
\bibitem [{\citenamefont {Lindblom}(1992)}]{lindblom_determining_1992}%
  \BibitemOpen
  \bibfield  {author} {\bibinfo {author} {\bibfnamefont {L.}~\bibnamefont {Lindblom}},\ }\bibfield  {title} {\bibinfo {title} {Determining the {Nuclear} {Equation} of {State} from {Neutron}-{Star} {Masses} and {Radii}},\ }\href {https://doi.org/10.1086/171882} {\bibfield  {journal} {\bibinfo  {journal} {The Astrophysical Journal}\ }\textbf {\bibinfo {volume} {398}},\ \bibinfo {pages} {569} (\bibinfo {year} {1992})},\ \bibinfo {note} {aDS Bibcode: 1992ApJ...398..569L}\BibitemShut {NoStop}%
\bibitem [{\citenamefont {Oppenheimer}\ and\ \citenamefont {Volkoff}(1939)}]{oppenheimer_massive_1939}%
  \BibitemOpen
  \bibfield  {author} {\bibinfo {author} {\bibfnamefont {J.~R.}\ \bibnamefont {Oppenheimer}}\ and\ \bibinfo {author} {\bibfnamefont {G.~M.}\ \bibnamefont {Volkoff}},\ }\bibfield  {title} {\bibinfo {title} {On {Massive} {Neutron} {Cores}},\ }\href {https://doi.org/10.1103/PhysRev.55.374} {\bibfield  {journal} {\bibinfo  {journal} {Physical Review}\ }\textbf {\bibinfo {volume} {55}},\ \bibinfo {pages} {374} (\bibinfo {year} {1939})}\BibitemShut {NoStop}%
\bibitem [{\citenamefont {Abbott}\ \emph {et~al.}(2016)\citenamefont {Abbott}, \citenamefont {Abbott}, \citenamefont {Abbott}, \citenamefont {Abernathy}, \citenamefont {Acernese}, \citenamefont {Ackley}, \citenamefont {Adams}, \citenamefont {Adams}, \citenamefont {Addesso}, \citenamefont {Adhikari} \emph {et~al.}}]{abbott2016observation}%
  \BibitemOpen
  \bibfield  {author} {\bibinfo {author} {\bibfnamefont {B.~P.}\ \bibnamefont {Abbott}}, \bibinfo {author} {\bibfnamefont {R.}~\bibnamefont {Abbott}}, \bibinfo {author} {\bibfnamefont {T.~D.}\ \bibnamefont {Abbott}}, \bibinfo {author} {\bibfnamefont {M.~R.}\ \bibnamefont {Abernathy}}, \bibinfo {author} {\bibfnamefont {F.}~\bibnamefont {Acernese}}, \bibinfo {author} {\bibfnamefont {K.}~\bibnamefont {Ackley}}, \bibinfo {author} {\bibfnamefont {C.}~\bibnamefont {Adams}}, \bibinfo {author} {\bibfnamefont {T.}~\bibnamefont {Adams}}, \bibinfo {author} {\bibfnamefont {P.}~\bibnamefont {Addesso}}, \bibinfo {author} {\bibfnamefont {R.~X.}\ \bibnamefont {Adhikari}}, \emph {et~al.},\ }\bibfield  {title} {\bibinfo {title} {Observation of gravitational waves from a binary black hole merger},\ }\href@noop {} {\bibfield  {journal} {\bibinfo  {journal} {Physical review letters}\ }\textbf {\bibinfo {volume} {116}},\ \bibinfo {pages} {061102} (\bibinfo {year} {2016})}\BibitemShut {NoStop}%
\bibitem [{\citenamefont {{The LIGO Scientific Collaboration}}\ \emph {et~al.}(2018)\citenamefont {{The LIGO Scientific Collaboration}}, \citenamefont {{The Virgo Collaboration}}, \citenamefont {Abbott}, \citenamefont {Abbott}, \citenamefont {Abbott} \emph {et~al.}}]{collaboration_gw170817_2018}%
  \BibitemOpen
  \bibfield  {author} {\bibinfo {author} {\bibnamefont {{The LIGO Scientific Collaboration}}}, \bibinfo {author} {\bibnamefont {{The Virgo Collaboration}}}, \bibinfo {author} {\bibfnamefont {B.~P.}\ \bibnamefont {Abbott}}, \bibinfo {author} {\bibfnamefont {R.}~\bibnamefont {Abbott}}, \bibinfo {author} {\bibfnamefont {T.~D.}\ \bibnamefont {Abbott}}, \emph {et~al.},\ }\bibfield  {title} {\bibinfo {title} {{GW170817}: {Measurements} of {Neutron} {Star} {Radii} and {Equation} of {State}},\ }\href {https://doi.org/10.1103/PhysRevLett.121.161101} {\bibfield  {journal} {\bibinfo  {journal} {Physical Review Letters}\ }\textbf {\bibinfo {volume} {121}},\ \bibinfo {pages} {161101} (\bibinfo {year} {2018})},\ \bibinfo {note} {arXiv:1805.11581 [gr-qc]}\BibitemShut {NoStop}%
\bibitem [{\citenamefont {Chatziioannou}(2020)}]{chatziioannou_neutron-star_2020}%
  \BibitemOpen
  \bibfield  {author} {\bibinfo {author} {\bibfnamefont {K.}~\bibnamefont {Chatziioannou}},\ }\bibfield  {title} {\bibinfo {title} {Neutron-star tidal deformability and equation-of-state constraints},\ }\href {https://doi.org/10.1007/s10714-020-02754-3} {\bibfield  {journal} {\bibinfo  {journal} {General Relativity and Gravitation}\ }\textbf {\bibinfo {volume} {52}},\ \bibinfo {pages} {109} (\bibinfo {year} {2020})}\BibitemShut {NoStop}%
\bibitem [{\citenamefont {{The LIGO Scientific Collaboration}}\ \emph {et~al.}(2015)\citenamefont {{The LIGO Scientific Collaboration}}, \citenamefont {Aasi}, \citenamefont {Abbott}, \citenamefont {Abbott}, \citenamefont {Abbott}, \citenamefont {Abernathy}, \citenamefont {Ackley}, \citenamefont {Adams}, \citenamefont {Adams}, \citenamefont {Addesso} \emph {et~al.}}]{ligo2015advanced}%
  \BibitemOpen
  \bibfield  {author} {\bibinfo {author} {\bibnamefont {{The LIGO Scientific Collaboration}}}, \bibinfo {author} {\bibfnamefont {J.}~\bibnamefont {Aasi}}, \bibinfo {author} {\bibfnamefont {B.}~\bibnamefont {Abbott}}, \bibinfo {author} {\bibfnamefont {R.}~\bibnamefont {Abbott}}, \bibinfo {author} {\bibfnamefont {T.}~\bibnamefont {Abbott}}, \bibinfo {author} {\bibfnamefont {M.}~\bibnamefont {Abernathy}}, \bibinfo {author} {\bibfnamefont {K.}~\bibnamefont {Ackley}}, \bibinfo {author} {\bibfnamefont {C.}~\bibnamefont {Adams}}, \bibinfo {author} {\bibfnamefont {T.}~\bibnamefont {Adams}}, \bibinfo {author} {\bibfnamefont {P.}~\bibnamefont {Addesso}}, \emph {et~al.},\ }\bibfield  {title} {\bibinfo {title} {Advanced ligo},\ }\href@noop {} {\bibfield  {journal} {\bibinfo  {journal} {Classical and quantum gravity}\ }\textbf {\bibinfo {volume} {32}},\ \bibinfo {pages} {074001} (\bibinfo {year} {2015})}\BibitemShut {NoStop}%
\bibitem [{\citenamefont {Acernese}\ \emph {et~al.}(2014)\citenamefont {Acernese}, \citenamefont {Agathos}, \citenamefont {Agatsuma}, \citenamefont {Aisa}, \citenamefont {Allemandou} \emph {et~al.}}]{acernese_advanced_2014}%
  \BibitemOpen
  \bibfield  {author} {\bibinfo {author} {\bibfnamefont {F.}~\bibnamefont {Acernese}}, \bibinfo {author} {\bibfnamefont {M.}~\bibnamefont {Agathos}}, \bibinfo {author} {\bibfnamefont {K.}~\bibnamefont {Agatsuma}}, \bibinfo {author} {\bibfnamefont {D.}~\bibnamefont {Aisa}}, \bibinfo {author} {\bibfnamefont {N.}~\bibnamefont {Allemandou}}, \emph {et~al.},\ }\bibfield  {title} {\bibinfo {title} {Advanced {Virgo}: a second-generation interferometric gravitational wave detector},\ }\href {https://doi.org/10.1088/0264-9381/32/2/024001} {\bibfield  {journal} {\bibinfo  {journal} {Classical and Quantum Gravity}\ }\textbf {\bibinfo {volume} {32}},\ \bibinfo {pages} {024001} (\bibinfo {year} {2014})}\BibitemShut {NoStop}%
\bibitem [{\citenamefont {{The LIGO Scientific Collaboration}}\ \emph {et~al.}(2017)\citenamefont {{The LIGO Scientific Collaboration}}, \citenamefont {{The Virgo Collaboration}}, \citenamefont {Abbott}, \citenamefont {Abbott}, \citenamefont {Abbott}, \citenamefont {Acernese} \emph {et~al.}}]{abbott_gw170817_2017}%
  \BibitemOpen
  \bibfield  {author} {\bibinfo {author} {\bibnamefont {{The LIGO Scientific Collaboration}}}, \bibinfo {author} {\bibnamefont {{The Virgo Collaboration}}}, \bibinfo {author} {\bibfnamefont {B.}~\bibnamefont {Abbott}}, \bibinfo {author} {\bibfnamefont {R.}~\bibnamefont {Abbott}}, \bibinfo {author} {\bibfnamefont {T.}~\bibnamefont {Abbott}}, \bibinfo {author} {\bibfnamefont {F.}~\bibnamefont {Acernese}}, \emph {et~al.},\ }\bibfield  {title} {\bibinfo {title} {{GW170817}: {Observation} of {Gravitational} {Waves} from a {Binary} {Neutron} {Star} {Inspiral}},\ }\href {https://doi.org/10.1103/PhysRevLett.119.161101} {\bibfield  {journal} {\bibinfo  {journal} {Physical Review Letters}\ }\textbf {\bibinfo {volume} {119}},\ \bibinfo {pages} {161101} (\bibinfo {year} {2017})}\BibitemShut {NoStop}%
\bibitem [{\citenamefont {{The LIGO Scientific Collaboration}}\ \emph {et~al.}(2020{\natexlab{a}})\citenamefont {{The LIGO Scientific Collaboration}}, \citenamefont {{The Virgo Collaboration}}, \citenamefont {Abbott}, \citenamefont {Abbott} \emph {et~al.}}]{collaboration_gw190425_2020}%
  \BibitemOpen
  \bibfield  {author} {\bibinfo {author} {\bibnamefont {{The LIGO Scientific Collaboration}}}, \bibinfo {author} {\bibnamefont {{The Virgo Collaboration}}}, \bibinfo {author} {\bibfnamefont {B.~P.}\ \bibnamefont {Abbott}}, \bibinfo {author} {\bibfnamefont {R.}~\bibnamefont {Abbott}}, \emph {et~al.},\ }\bibfield  {title} {\bibinfo {title} {{GW190425}: {Observation} of a {Compact} {Binary} {Coalescence} with {Total} {Mass} $\,\sim 3.4\,{M}_{\odot}$},\ }\href {https://doi.org/10.3847/2041-8213/ab75f5} {\bibfield  {journal} {\bibinfo  {journal} {The Astrophysical Journal Letters}\ }\textbf {\bibinfo {volume} {892}},\ \bibinfo {pages} {L3} (\bibinfo {year} {2020}{\natexlab{a}})},\ \bibinfo {note} {arXiv:2001.01761 [astro-ph.HE]}\BibitemShut {NoStop}%
\bibitem [{\citenamefont {Effler}\ \emph {et~al.}(2023)\citenamefont {Effler}, \citenamefont {Fritschel}, \citenamefont {Hall},\ and\ \citenamefont {Landry}}]{effler2023roadmap}%
  \BibitemOpen
  \bibfield  {author} {\bibinfo {author} {\bibfnamefont {A.}~\bibnamefont {Effler}}, \bibinfo {author} {\bibfnamefont {P.}~\bibnamefont {Fritschel}}, \bibinfo {author} {\bibfnamefont {E.}~\bibnamefont {Hall}},\ and\ \bibinfo {author} {\bibfnamefont {M.}~\bibnamefont {Landry}},\ }\bibfield  {title} {\bibinfo {title} {A roadmap for the ligo observatories in the era of cosmic explorer},\ }\href@noop {} {\bibfield  {journal} {\bibinfo  {journal} {LIGO Report}\ } (\bibinfo {year} {2023})}\BibitemShut {NoStop}%
\bibitem [{\citenamefont {Saleem}\ \emph {et~al.}(2022)\citenamefont {Saleem}, \citenamefont {Rana}, \citenamefont {Gayathri}, \citenamefont {Vijaykumar}, \citenamefont {Goyal}, \citenamefont {Sachdev}, \citenamefont {Suresh}, \citenamefont {Sudhagar}, \citenamefont {Mukherjee}, \citenamefont {Gaur}, \citenamefont {Sathyaprakash}, \citenamefont {Pai}, \citenamefont {Adhikari}, \citenamefont {Ajith},\ and\ \citenamefont {Bose}}]{saleem_science_2022}%
  \BibitemOpen
  \bibfield  {author} {\bibinfo {author} {\bibfnamefont {M.}~\bibnamefont {Saleem}}, \bibinfo {author} {\bibfnamefont {J.}~\bibnamefont {Rana}}, \bibinfo {author} {\bibfnamefont {V.}~\bibnamefont {Gayathri}}, \bibinfo {author} {\bibfnamefont {A.}~\bibnamefont {Vijaykumar}}, \bibinfo {author} {\bibfnamefont {S.}~\bibnamefont {Goyal}}, \bibinfo {author} {\bibfnamefont {S.}~\bibnamefont {Sachdev}}, \bibinfo {author} {\bibfnamefont {J.}~\bibnamefont {Suresh}}, \bibinfo {author} {\bibfnamefont {S.}~\bibnamefont {Sudhagar}}, \bibinfo {author} {\bibfnamefont {A.}~\bibnamefont {Mukherjee}}, \bibinfo {author} {\bibfnamefont {G.}~\bibnamefont {Gaur}}, \bibinfo {author} {\bibfnamefont {B.}~\bibnamefont {Sathyaprakash}}, \bibinfo {author} {\bibfnamefont {A.}~\bibnamefont {Pai}}, \bibinfo {author} {\bibfnamefont {R.~X.}\ \bibnamefont {Adhikari}}, \bibinfo {author} {\bibfnamefont {P.}~\bibnamefont {Ajith}},\ and\ \bibinfo {author} {\bibfnamefont {S.}~\bibnamefont {Bose}},\ }\bibfield  {title} {\bibinfo {title} {The science
  case for {LIGO}-{India}},\ }\href {https://doi.org/10.1088/1361-6382/ac3b99} {\bibfield  {journal} {\bibinfo  {journal} {Classical and Quantum Gravity}\ }\textbf {\bibinfo {volume} {39}},\ \bibinfo {pages} {025004} (\bibinfo {year} {2022})}\BibitemShut {NoStop}%
\bibitem [{\citenamefont {Punturo}\ \emph {et~al.}(2010)\citenamefont {Punturo}, \citenamefont {Abernathy}, \citenamefont {Acernese}, \citenamefont {Allen}, \citenamefont {Andersson} \emph {et~al.}}]{punturo_third_2010}%
  \BibitemOpen
  \bibfield  {author} {\bibinfo {author} {\bibfnamefont {M.}~\bibnamefont {Punturo}}, \bibinfo {author} {\bibfnamefont {M.}~\bibnamefont {Abernathy}}, \bibinfo {author} {\bibfnamefont {F.}~\bibnamefont {Acernese}}, \bibinfo {author} {\bibfnamefont {B.}~\bibnamefont {Allen}}, \bibinfo {author} {\bibfnamefont {N.}~\bibnamefont {Andersson}}, \emph {et~al.},\ }\bibfield  {title} {\bibinfo {title} {The third generation of gravitational wave observatories and their science reach},\ }\href {https://doi.org/10.1088/0264-9381/27/8/084007} {\bibfield  {journal} {\bibinfo  {journal} {Classical and Quantum Gravity}\ }\textbf {\bibinfo {volume} {27}},\ \bibinfo {pages} {084007} (\bibinfo {year} {2010})}\BibitemShut {NoStop}%
\bibitem [{\citenamefont {Evans}\ \emph {et~al.}(2023)\citenamefont {Evans}, \citenamefont {Corsi}, \citenamefont {Afle}, \citenamefont {Ananyeva}, \citenamefont {Arun} \emph {et~al.}}]{evans_cosmic_2023}%
  \BibitemOpen
  \bibfield  {author} {\bibinfo {author} {\bibfnamefont {M.}~\bibnamefont {Evans}}, \bibinfo {author} {\bibfnamefont {A.}~\bibnamefont {Corsi}}, \bibinfo {author} {\bibfnamefont {C.}~\bibnamefont {Afle}}, \bibinfo {author} {\bibfnamefont {A.}~\bibnamefont {Ananyeva}}, \bibinfo {author} {\bibfnamefont {K.~G.}\ \bibnamefont {Arun}}, \emph {et~al.},\ }\href {https://doi.org/10.48550/arXiv.2306.13745} {\bibinfo {title} {Cosmic {Explorer}: {A} {Submission} to the {NSF} {MPSAC} {ngGW} {Subcommittee}}} (\bibinfo {year} {2023}),\ \bibinfo {note} {arXiv:2306.13745 [astro-ph.IM]}\BibitemShut {NoStop}%
\bibitem [{\citenamefont {Singh}\ \emph {et~al.}(2022)\citenamefont {Singh}, \citenamefont {Bulik}, \citenamefont {Belczynski},\ and\ \citenamefont {Askar}}]{singh_exploring_2022}%
  \BibitemOpen
  \bibfield  {author} {\bibinfo {author} {\bibfnamefont {N.}~\bibnamefont {Singh}}, \bibinfo {author} {\bibfnamefont {T.}~\bibnamefont {Bulik}}, \bibinfo {author} {\bibfnamefont {K.}~\bibnamefont {Belczynski}},\ and\ \bibinfo {author} {\bibfnamefont {A.}~\bibnamefont {Askar}},\ }\bibfield  {title} {\bibinfo {title} {Exploring compact binary populations with the {Einstein} {Telescope}},\ }\href {https://doi.org/10.1051/0004-6361/202142856} {\bibfield  {journal} {\bibinfo  {journal} {Astronomy \& Astrophysics}\ }\textbf {\bibinfo {volume} {667}},\ \bibinfo {pages} {A2} (\bibinfo {year} {2022})}\BibitemShut {NoStop}%
\bibitem [{\citenamefont {Gendreau}\ \emph {et~al.}(2016)\citenamefont {Gendreau}, \citenamefont {Arzoumanian}, \citenamefont {Adkins}, \citenamefont {Albert}, \citenamefont {Anders} \emph {et~al.}}]{gendreau_neutron_2016}%
  \BibitemOpen
  \bibfield  {author} {\bibinfo {author} {\bibfnamefont {K.~C.}\ \bibnamefont {Gendreau}}, \bibinfo {author} {\bibfnamefont {Z.}~\bibnamefont {Arzoumanian}}, \bibinfo {author} {\bibfnamefont {P.~W.}\ \bibnamefont {Adkins}}, \bibinfo {author} {\bibfnamefont {C.~L.}\ \bibnamefont {Albert}}, \bibinfo {author} {\bibfnamefont {J.~F.}\ \bibnamefont {Anders}}, \emph {et~al.},\ }\bibfield  {title} {\bibinfo {title} {The {Neutron} star {Interior} {Composition} {Explorer} ({NICER}): design and development},\ }in\ \href {https://doi.org/10.1117/12.2231304} {\emph {\bibinfo {booktitle} {Space {Telescopes} and {Instrumentation} 2016: {Ultraviolet} to {Gamma} {Ray}}}},\ Vol.\ \bibinfo {volume} {9905}\ (\bibinfo  {publisher} {SPIE},\ \bibinfo {year} {2016})\ p.\ \bibinfo {pages} {420}\BibitemShut {NoStop}%
\bibitem [{\citenamefont {Watts}\ \emph {et~al.}(2018)\citenamefont {Watts}, \citenamefont {Yu}, \citenamefont {Poutanen}, \citenamefont {Zhang}, \citenamefont {Bhattacharyya} \emph {et~al.}}]{watts_dense_2018}%
  \BibitemOpen
  \bibfield  {author} {\bibinfo {author} {\bibfnamefont {A.~L.}\ \bibnamefont {Watts}}, \bibinfo {author} {\bibfnamefont {W.}~\bibnamefont {Yu}}, \bibinfo {author} {\bibfnamefont {J.}~\bibnamefont {Poutanen}}, \bibinfo {author} {\bibfnamefont {S.}~\bibnamefont {Zhang}}, \bibinfo {author} {\bibfnamefont {S.}~\bibnamefont {Bhattacharyya}}, \emph {et~al.},\ }\bibfield  {title} {\bibinfo {title} {Dense matter with {eXTP}},\ }\href {https://doi.org/10.1007/s11433-017-9188-4} {\bibfield  {journal} {\bibinfo  {journal} {Science China Physics, Mechanics \& Astronomy}\ }\textbf {\bibinfo {volume} {62}},\ \bibinfo {pages} {29503} (\bibinfo {year} {2018})}\BibitemShut {NoStop}%
\bibitem [{\citenamefont {Read}\ \emph {et~al.}(2009)\citenamefont {Read}, \citenamefont {Lackey}, \citenamefont {Owen},\ and\ \citenamefont {Friedman}}]{read_constraints_2009}%
  \BibitemOpen
  \bibfield  {author} {\bibinfo {author} {\bibfnamefont {J.~S.}\ \bibnamefont {Read}}, \bibinfo {author} {\bibfnamefont {B.~D.}\ \bibnamefont {Lackey}}, \bibinfo {author} {\bibfnamefont {B.~J.}\ \bibnamefont {Owen}},\ and\ \bibinfo {author} {\bibfnamefont {J.~L.}\ \bibnamefont {Friedman}},\ }\bibfield  {title} {\bibinfo {title} {Constraints on a phenomenologically parametrized neutron-star equation of state},\ }\href {https://doi.org/10.1103/PhysRevD.79.124032} {\bibfield  {journal} {\bibinfo  {journal} {Physical Review D}\ }\textbf {\bibinfo {volume} {79}},\ \bibinfo {pages} {124032} (\bibinfo {year} {2009})}\BibitemShut {NoStop}%
\bibitem [{\citenamefont {Lindblom}(2010)}]{lindblom_spectral_2010}%
  \BibitemOpen
  \bibfield  {author} {\bibinfo {author} {\bibfnamefont {L.}~\bibnamefont {Lindblom}},\ }\bibfield  {title} {\bibinfo {title} {Spectral representations of neutron-star equations of state},\ }\href {https://doi.org/10.1103/PhysRevD.82.103011} {\bibfield  {journal} {\bibinfo  {journal} {Physical Review D}\ }\textbf {\bibinfo {volume} {82}},\ \bibinfo {pages} {103011} (\bibinfo {year} {2010})}\BibitemShut {NoStop}%
\bibitem [{\citenamefont {{The LIGO Scientific Collaboration}}\ \emph {et~al.}(2020{\natexlab{b}})\citenamefont {{The LIGO Scientific Collaboration}}, \citenamefont {{The Virgo Collaboration}}, \citenamefont {Abbott}, \citenamefont {Abbott}, \citenamefont {Abbott} \emph {et~al.}}]{collaboration_model_2020}%
  \BibitemOpen
  \bibfield  {author} {\bibinfo {author} {\bibnamefont {{The LIGO Scientific Collaboration}}}, \bibinfo {author} {\bibnamefont {{The Virgo Collaboration}}}, \bibinfo {author} {\bibfnamefont {B.~P.}\ \bibnamefont {Abbott}}, \bibinfo {author} {\bibfnamefont {R.}~\bibnamefont {Abbott}}, \bibinfo {author} {\bibfnamefont {T.~D.}\ \bibnamefont {Abbott}}, \emph {et~al.},\ }\bibfield  {title} {\bibinfo {title} {Model comparison from {LIGO}-{Virgo} data on {GW170817}'s binary components and consequences for the merger remnant},\ }\href {https://doi.org/10.1088/1361-6382/ab5f7c} {\bibfield  {journal} {\bibinfo  {journal} {Classical and Quantum Gravity}\ }\textbf {\bibinfo {volume} {37}},\ \bibinfo {pages} {045006} (\bibinfo {year} {2020}{\natexlab{b}})},\ \bibinfo {note} {arXiv:1908.01012 [gr-qc]}\BibitemShut {NoStop}%
\bibitem [{\citenamefont {Kobyzev}\ \emph {et~al.}(2021)\citenamefont {Kobyzev}, \citenamefont {Prince},\ and\ \citenamefont {Brubaker}}]{kobyzev_normalizing_2021}%
  \BibitemOpen
  \bibfield  {author} {\bibinfo {author} {\bibfnamefont {I.}~\bibnamefont {Kobyzev}}, \bibinfo {author} {\bibfnamefont {S.~J.}\ \bibnamefont {Prince}},\ and\ \bibinfo {author} {\bibfnamefont {M.~A.}\ \bibnamefont {Brubaker}},\ }\bibfield  {title} {\bibinfo {title} {Normalizing {Flows}: {An} {Introduction} and {Review} of {Current} {Methods}},\ }\href {https://doi.org/10.1109/TPAMI.2020.2992934} {\bibfield  {journal} {\bibinfo  {journal} {IEEE Transactions on Pattern Analysis and Machine Intelligence}\ }\textbf {\bibinfo {volume} {43}},\ \bibinfo {pages} {3964} (\bibinfo {year} {2021})}\BibitemShut {NoStop}%
\bibitem [{\citenamefont {Adamcewicz}\ \emph {et~al.}(2026)\citenamefont {Adamcewicz}, \citenamefont {McDougall}, \citenamefont {Lasky},\ and\ \citenamefont {Thrane}}]{adamcewicz_fortifying_2026}%
  \BibitemOpen
  \bibfield  {author} {\bibinfo {author} {\bibfnamefont {C.}~\bibnamefont {Adamcewicz}}, \bibinfo {author} {\bibfnamefont {H.}~\bibnamefont {McDougall}}, \bibinfo {author} {\bibfnamefont {P.~D.}\ \bibnamefont {Lasky}},\ and\ \bibinfo {author} {\bibfnamefont {E.}~\bibnamefont {Thrane}},\ }\bibfield  {title} {\bibinfo {title} {Fortifying gravitational-wave population inference with normalizing flows},\ }\href {https://doi.org/10.1103/qq4j-1nx6} {\bibfield  {journal} {\bibinfo  {journal} {Physical Review D}\ }\textbf {\bibinfo {volume} {114}},\ \bibinfo {pages} {043057} (\bibinfo {year} {2026})}\BibitemShut {NoStop}%
\bibitem [{\citenamefont {Dax}\ \emph {et~al.}(2021)\citenamefont {Dax}, \citenamefont {Green}, \citenamefont {Gair}, \citenamefont {Macke}, \citenamefont {Buonanno},\ and\ \citenamefont {Schölkopf}}]{dax_real-time_2021}%
  \BibitemOpen
  \bibfield  {author} {\bibinfo {author} {\bibfnamefont {M.}~\bibnamefont {Dax}}, \bibinfo {author} {\bibfnamefont {S.~R.}\ \bibnamefont {Green}}, \bibinfo {author} {\bibfnamefont {J.}~\bibnamefont {Gair}}, \bibinfo {author} {\bibfnamefont {J.~H.}\ \bibnamefont {Macke}}, \bibinfo {author} {\bibfnamefont {A.}~\bibnamefont {Buonanno}},\ and\ \bibinfo {author} {\bibfnamefont {B.}~\bibnamefont {Schölkopf}},\ }\bibfield  {title} {\bibinfo {title} {Real-{Time} {Gravitational} {Wave} {Science} with {Neural} {Posterior} {Estimation}},\ }\href {https://doi.org/10.1103/PhysRevLett.127.241103} {\bibfield  {journal} {\bibinfo  {journal} {Physical Review Letters}\ }\textbf {\bibinfo {volume} {127}},\ \bibinfo {pages} {241103} (\bibinfo {year} {2021})}\BibitemShut {NoStop}%
\bibitem [{\citenamefont {Dax}\ \emph {et~al.}(2025)\citenamefont {Dax}, \citenamefont {Green}, \citenamefont {Gair}, \citenamefont {Gupte}, \citenamefont {Pürrer} \emph {et~al.}}]{dax_real-time_2025}%
  \BibitemOpen
  \bibfield  {author} {\bibinfo {author} {\bibfnamefont {M.}~\bibnamefont {Dax}}, \bibinfo {author} {\bibfnamefont {S.~R.}\ \bibnamefont {Green}}, \bibinfo {author} {\bibfnamefont {J.}~\bibnamefont {Gair}}, \bibinfo {author} {\bibfnamefont {N.}~\bibnamefont {Gupte}}, \bibinfo {author} {\bibfnamefont {M.}~\bibnamefont {Pürrer}}, \emph {et~al.},\ }\bibfield  {title} {\bibinfo {title} {Real-time gravitational-wave inference for binary neutron stars using machine learning},\ }\href {https://doi.org/10.1038/s41586-025-08593-z} {\bibfield  {journal} {\bibinfo  {journal} {Nature}\ }\textbf {\bibinfo {volume} {639}},\ \bibinfo {pages} {49} (\bibinfo {year} {2025})},\ \bibinfo {note} {arXiv:2407.09602 [gr-qc]}\BibitemShut {NoStop}%
\bibitem [{\citenamefont {Koehn}\ \emph {et~al.}(2026)\citenamefont {Koehn}, \citenamefont {Wouters}, \citenamefont {Sadeh}, \citenamefont {Pang}, \citenamefont {Bulla}, \citenamefont {Van Den Broeck}, \citenamefont {Coughlin},\ and\ \citenamefont {Dietrich}}]{Koehn_2026}%
  \BibitemOpen
  \bibfield  {author} {\bibinfo {author} {\bibfnamefont {H.}~\bibnamefont {Koehn}}, \bibinfo {author} {\bibfnamefont {T.}~\bibnamefont {Wouters}}, \bibinfo {author} {\bibfnamefont {G.}~\bibnamefont {Sadeh}}, \bibinfo {author} {\bibfnamefont {P.~T.~H.}\ \bibnamefont {Pang}}, \bibinfo {author} {\bibfnamefont {M.}~\bibnamefont {Bulla}}, \bibinfo {author} {\bibfnamefont {C.}~\bibnamefont {Van Den Broeck}}, \bibinfo {author} {\bibfnamefont {M.~W.}\ \bibnamefont {Coughlin}},\ and\ \bibinfo {author} {\bibfnamefont {T.}~\bibnamefont {Dietrich}},\ }\bibfield  {title} {\bibinfo {title} {Binary neutron stars in the next-generation era: multimessenger detection prospects and constraints on the equation of state, mass distribution, and cosmology},\ }\bibfield  {journal} {\bibinfo  {journal} {Monthly Notices of the Royal Astronomical Society}\ }\textbf {\bibinfo {volume} {553}},\ \href {https://doi.org/10.1093/mnras/stag1948} {10.1093/mnras/stag1948} (\bibinfo {year} {2026})\BibitemShut {NoStop}%
\bibitem [{\citenamefont {Insley}\ \emph {et~al.}(2026)\citenamefont {Insley}, \citenamefont {Williams}, \citenamefont {Dhurkunde},\ and\ \citenamefont {Harry}}]{insley_normalizing_2026}%
  \BibitemOpen
  \bibfield  {author} {\bibinfo {author} {\bibfnamefont {S.}~\bibnamefont {Insley}}, \bibinfo {author} {\bibfnamefont {M.~J.}\ \bibnamefont {Williams}}, \bibinfo {author} {\bibfnamefont {R.}~\bibnamefont {Dhurkunde}},\ and\ \bibinfo {author} {\bibfnamefont {I.}~\bibnamefont {Harry}},\ }\href {https://doi.org/10.48550/arXiv.2604.26581} {\bibinfo {title} {Normalizing flows for density estimation in multi-detector gravitational-wave searches}} (\bibinfo {year} {2026}),\ \bibinfo {note} {arXiv:2604.26581 [astro-ph.HE]}\BibitemShut {NoStop}%
\bibitem [{\citenamefont {Langendorff}\ \emph {et~al.}(2023)\citenamefont {Langendorff}, \citenamefont {Kolmus}, \citenamefont {Janquart},\ and\ \citenamefont {Van Den~Broeck}}]{langendorff_normalizing_2023}%
  \BibitemOpen
  \bibfield  {author} {\bibinfo {author} {\bibfnamefont {J.}~\bibnamefont {Langendorff}}, \bibinfo {author} {\bibfnamefont {A.}~\bibnamefont {Kolmus}}, \bibinfo {author} {\bibfnamefont {J.}~\bibnamefont {Janquart}},\ and\ \bibinfo {author} {\bibfnamefont {C.}~\bibnamefont {Van Den~Broeck}},\ }\bibfield  {title} {\bibinfo {title} {Normalizing {Flows} as an {Avenue} to {Studying} {Overlapping} {Gravitational} {Wave} {Signals}},\ }\href {https://doi.org/10.1103/PhysRevLett.130.171402} {\bibfield  {journal} {\bibinfo  {journal} {Physical Review Letters}\ }\textbf {\bibinfo {volume} {130}},\ \bibinfo {pages} {171402} (\bibinfo {year} {2023})}\BibitemShut {NoStop}%
\bibitem [{\citenamefont {Stachurski}\ \emph {et~al.}(2024)\citenamefont {Stachurski}, \citenamefont {Messenger},\ and\ \citenamefont {Hendry}}]{stachurski_cosmological_2024}%
  \BibitemOpen
  \bibfield  {author} {\bibinfo {author} {\bibfnamefont {F.}~\bibnamefont {Stachurski}}, \bibinfo {author} {\bibfnamefont {C.}~\bibnamefont {Messenger}},\ and\ \bibinfo {author} {\bibfnamefont {M.}~\bibnamefont {Hendry}},\ }\bibfield  {title} {\bibinfo {title} {Cosmological inference using gravitational waves and normalizing flows},\ }\href {https://doi.org/10.1103/PhysRevD.109.123547} {\bibfield  {journal} {\bibinfo  {journal} {Physical Review D}\ }\textbf {\bibinfo {volume} {109}},\ \bibinfo {pages} {123547} (\bibinfo {year} {2024})}\BibitemShut {NoStop}%
\bibitem [{\citenamefont {McGinn}\ \emph {et~al.}(2024)\citenamefont {McGinn}, \citenamefont {Mukherjee}, \citenamefont {Irwin}, \citenamefont {Messenger}, \citenamefont {Williams},\ and\ \citenamefont {Heng}}]{mcginn2024rapidneutronstarequation}%
  \BibitemOpen
  \bibfield  {author} {\bibinfo {author} {\bibfnamefont {J.}~\bibnamefont {McGinn}}, \bibinfo {author} {\bibfnamefont {A.}~\bibnamefont {Mukherjee}}, \bibinfo {author} {\bibfnamefont {J.}~\bibnamefont {Irwin}}, \bibinfo {author} {\bibfnamefont {C.}~\bibnamefont {Messenger}}, \bibinfo {author} {\bibfnamefont {M.~J.}\ \bibnamefont {Williams}},\ and\ \bibinfo {author} {\bibfnamefont {I.~S.}\ \bibnamefont {Heng}},\ }\href {https://arxiv.org/abs/2403.17462} {\bibinfo {title} {Rapid neutron star equation of state inference with normalising flows}} (\bibinfo {year} {2024}),\ \Eprint {https://arxiv.org/abs/2403.17462} {arXiv:2403.17462 [gr-qc]} \BibitemShut {NoStop}%
\bibitem [{\citenamefont {Wouters}\ \emph {et~al.}(2026)\citenamefont {Wouters}, \citenamefont {Ng}, \citenamefont {Koehn}, \citenamefont {Gittins}, \citenamefont {Pang}, \citenamefont {Dietrich},\ and\ \citenamefont {Broeck}}]{wouters2026scalablesequentialinferenceneutron}%
  \BibitemOpen
  \bibfield  {author} {\bibinfo {author} {\bibfnamefont {T.}~\bibnamefont {Wouters}}, \bibinfo {author} {\bibfnamefont {T.~C.~K.}\ \bibnamefont {Ng}}, \bibinfo {author} {\bibfnamefont {H.}~\bibnamefont {Koehn}}, \bibinfo {author} {\bibfnamefont {F.}~\bibnamefont {Gittins}}, \bibinfo {author} {\bibfnamefont {P.~T.~H.}\ \bibnamefont {Pang}}, \bibinfo {author} {\bibfnamefont {T.}~\bibnamefont {Dietrich}},\ and\ \bibinfo {author} {\bibfnamefont {C.~V.~D.}\ \bibnamefont {Broeck}},\ }\href {https://arxiv.org/abs/2610.07975} {\bibinfo {title} {Scalable and sequential inference of the neutron star equation of state with the einstein telescope}} (\bibinfo {year} {2026}),\ \Eprint {https://arxiv.org/abs/2610.07975} {arXiv:2610.07975 [astro-ph.HE]} \BibitemShut {NoStop}%
\bibitem [{\citenamefont {Wouters}\ \emph {et~al.}(2025)\citenamefont {Wouters}, \citenamefont {Pang}, \citenamefont {Koehn}, \citenamefont {Rose}, \citenamefont {Somasundaram}, \citenamefont {Tews}, \citenamefont {Dietrich},\ and\ \citenamefont {Broeck}}]{wouters2025leveragingdifferentiableprogramminginverse}%
  \BibitemOpen
  \bibfield  {author} {\bibinfo {author} {\bibfnamefont {T.}~\bibnamefont {Wouters}}, \bibinfo {author} {\bibfnamefont {P.~T.~H.}\ \bibnamefont {Pang}}, \bibinfo {author} {\bibfnamefont {H.}~\bibnamefont {Koehn}}, \bibinfo {author} {\bibfnamefont {H.}~\bibnamefont {Rose}}, \bibinfo {author} {\bibfnamefont {R.}~\bibnamefont {Somasundaram}}, \bibinfo {author} {\bibfnamefont {I.}~\bibnamefont {Tews}}, \bibinfo {author} {\bibfnamefont {T.}~\bibnamefont {Dietrich}},\ and\ \bibinfo {author} {\bibfnamefont {C.~V.~D.}\ \bibnamefont {Broeck}},\ }\href {https://arxiv.org/abs/2504.15893} {\bibinfo {title} {Leveraging differentiable programming in the inverse problem of neutron stars}} (\bibinfo {year} {2025}),\ \Eprint {https://arxiv.org/abs/2504.15893} {arXiv:2504.15893 [astro-ph.HE]} \BibitemShut {NoStop}%
\bibitem [{\citenamefont {Lattimer}\ and\ \citenamefont {Prakash}(2001)}]{lattimer_neutron_2001}%
  \BibitemOpen
  \bibfield  {author} {\bibinfo {author} {\bibfnamefont {J.~M.}\ \bibnamefont {Lattimer}}\ and\ \bibinfo {author} {\bibfnamefont {M.}~\bibnamefont {Prakash}},\ }\bibfield  {title} {\bibinfo {title} {Neutron {Star} {Structure} and the {Equation} of {State}},\ }\href {https://doi.org/10.1086/319702} {\bibfield  {journal} {\bibinfo  {journal} {The Astrophysical Journal}\ }\textbf {\bibinfo {volume} {550}},\ \bibinfo {pages} {426} (\bibinfo {year} {2001})}\BibitemShut {NoStop}%
\bibitem [{\citenamefont {Miller}\ \emph {et~al.}(2019{\natexlab{a}})\citenamefont {Miller}, \citenamefont {Lamb}, \citenamefont {Dittmann}, \citenamefont {Bogdanov}, \citenamefont {Arzoumanian} \emph {et~al.}}]{miller_psr_2019}%
  \BibitemOpen
  \bibfield  {author} {\bibinfo {author} {\bibfnamefont {M.~C.}\ \bibnamefont {Miller}}, \bibinfo {author} {\bibfnamefont {F.~K.}\ \bibnamefont {Lamb}}, \bibinfo {author} {\bibfnamefont {A.~J.}\ \bibnamefont {Dittmann}}, \bibinfo {author} {\bibfnamefont {S.}~\bibnamefont {Bogdanov}}, \bibinfo {author} {\bibfnamefont {Z.}~\bibnamefont {Arzoumanian}}, \emph {et~al.},\ }\bibfield  {title} {\bibinfo {title} {{PSR} {J0030}+0451 {Mass} and {Radius} from {NICER} {Data} and {Implications} for the {Properties} of {Neutron} {Star} {Matter}},\ }\href {https://doi.org/10.3847/2041-8213/ab50c5} {\bibfield  {journal} {\bibinfo  {journal} {The Astrophysical Journal Letters}\ }\textbf {\bibinfo {volume} {887}},\ \bibinfo {pages} {L24} (\bibinfo {year} {2019}{\natexlab{a}})}\BibitemShut {NoStop}%
\bibitem [{\citenamefont {Miller}\ \emph {et~al.}(2026)\citenamefont {Miller}, \citenamefont {Dittmann}, \citenamefont {Holt}, \citenamefont {Lamb}, \citenamefont {Chirenti} \emph {et~al.}}]{miller_radius_2026}%
  \BibitemOpen
  \bibfield  {author} {\bibinfo {author} {\bibfnamefont {M.~C.}\ \bibnamefont {Miller}}, \bibinfo {author} {\bibfnamefont {A.~J.}\ \bibnamefont {Dittmann}}, \bibinfo {author} {\bibfnamefont {I.~M.}\ \bibnamefont {Holt}}, \bibinfo {author} {\bibfnamefont {F.~K.}\ \bibnamefont {Lamb}}, \bibinfo {author} {\bibfnamefont {C.}~\bibnamefont {Chirenti}}, \emph {et~al.},\ }\bibfield  {title} {\bibinfo {title} {The {Radius} of {PSR} {J0437}–4715 from {NICER} {Data}},\ }\href {https://doi.org/10.3847/2041-8213/ae5057} {\bibfield  {journal} {\bibinfo  {journal} {The Astrophysical Journal Letters}\ }\textbf {\bibinfo {volume} {1000}},\ \bibinfo {pages} {L48} (\bibinfo {year} {2026})}\BibitemShut {NoStop}%
\bibitem [{\citenamefont {Miller}\ \emph {et~al.}(2021)\citenamefont {Miller}, \citenamefont {Lamb}, \citenamefont {Dittmann}, \citenamefont {Bogdanov}, \citenamefont {Arzoumanian} \emph {et~al.}}]{miller_radius_2021}%
  \BibitemOpen
  \bibfield  {author} {\bibinfo {author} {\bibfnamefont {M.~C.}\ \bibnamefont {Miller}}, \bibinfo {author} {\bibfnamefont {F.~K.}\ \bibnamefont {Lamb}}, \bibinfo {author} {\bibfnamefont {A.~J.}\ \bibnamefont {Dittmann}}, \bibinfo {author} {\bibfnamefont {S.}~\bibnamefont {Bogdanov}}, \bibinfo {author} {\bibfnamefont {Z.}~\bibnamefont {Arzoumanian}}, \emph {et~al.},\ }\bibfield  {title} {\bibinfo {title} {The {Radius} of {PSR} {J0740}+6620 from {NICER} and {XMM}-{Newton} {Data}},\ }\href {https://doi.org/10.3847/2041-8213/ac089b} {\bibfield  {journal} {\bibinfo  {journal} {The Astrophysical Journal Letters}\ }\textbf {\bibinfo {volume} {918}},\ \bibinfo {pages} {L28} (\bibinfo {year} {2021})}\BibitemShut {NoStop}%
\bibitem [{\citenamefont {Carney}\ \emph {et~al.}(2018)\citenamefont {Carney}, \citenamefont {Wade},\ and\ \citenamefont {Irwin}}]{carney_comparing_2018}%
  \BibitemOpen
  \bibfield  {author} {\bibinfo {author} {\bibfnamefont {M.~F.}\ \bibnamefont {Carney}}, \bibinfo {author} {\bibfnamefont {L.~E.}\ \bibnamefont {Wade}},\ and\ \bibinfo {author} {\bibfnamefont {B.~S.}\ \bibnamefont {Irwin}},\ }\bibfield  {title} {\bibinfo {title} {Comparing two models for measuring the neutron star equation of state from gravitational-wave signals},\ }\href {https://doi.org/10.1103/PhysRevD.98.063004} {\bibfield  {journal} {\bibinfo  {journal} {Physical Review D}\ }\textbf {\bibinfo {volume} {98}},\ \bibinfo {pages} {063004} (\bibinfo {year} {2018})}\BibitemShut {NoStop}%
\bibitem [{\citenamefont {Douchin}\ and\ \citenamefont {Haensel}(2001)}]{douchin_unified_2001}%
  \BibitemOpen
  \bibfield  {author} {\bibinfo {author} {\bibfnamefont {F.}~\bibnamefont {Douchin}}\ and\ \bibinfo {author} {\bibfnamefont {P.}~\bibnamefont {Haensel}},\ }\bibfield  {title} {\bibinfo {title} {A unified equation of state of dense matter and neutron star structure},\ }\href {https://doi.org/10.1051/0004-6361:20011402} {\bibfield  {journal} {\bibinfo  {journal} {Astronomy \& Astrophysics}\ }\textbf {\bibinfo {volume} {380}},\ \bibinfo {pages} {151} (\bibinfo {year} {2001})}\BibitemShut {NoStop}%
\bibitem [{\citenamefont {Demorest}\ \emph {et~al.}(2010)\citenamefont {Demorest}, \citenamefont {Pennucci}, \citenamefont {Ransom}, \citenamefont {Roberts},\ and\ \citenamefont {Hessels}}]{demorest_shapiro_2010}%
  \BibitemOpen
  \bibfield  {author} {\bibinfo {author} {\bibfnamefont {P.}~\bibnamefont {Demorest}}, \bibinfo {author} {\bibfnamefont {T.}~\bibnamefont {Pennucci}}, \bibinfo {author} {\bibfnamefont {S.}~\bibnamefont {Ransom}}, \bibinfo {author} {\bibfnamefont {M.}~\bibnamefont {Roberts}},\ and\ \bibinfo {author} {\bibfnamefont {J.}~\bibnamefont {Hessels}},\ }\bibfield  {title} {\bibinfo {title} {Shapiro delay measurement of a two solar mass neutron star},\ }\href {https://doi.org/10.1038/nature09466} {\bibfield  {journal} {\bibinfo  {journal} {Nature}\ }\textbf {\bibinfo {volume} {467}},\ \bibinfo {pages} {1081} (\bibinfo {year} {2010})},\ \bibinfo {note} {arXiv:1010.5788 [astro-ph.HE]}\BibitemShut {NoStop}%
\bibitem [{\citenamefont {Romani}\ \emph {et~al.}(2022)\citenamefont {Romani}, \citenamefont {Kandel}, \citenamefont {Filippenko}, \citenamefont {Brink},\ and\ \citenamefont {Zheng}}]{romani_psr_2022}%
  \BibitemOpen
  \bibfield  {author} {\bibinfo {author} {\bibfnamefont {R.~W.}\ \bibnamefont {Romani}}, \bibinfo {author} {\bibfnamefont {D.}~\bibnamefont {Kandel}}, \bibinfo {author} {\bibfnamefont {A.~V.}\ \bibnamefont {Filippenko}}, \bibinfo {author} {\bibfnamefont {T.~G.}\ \bibnamefont {Brink}},\ and\ \bibinfo {author} {\bibfnamefont {W.}~\bibnamefont {Zheng}},\ }\bibfield  {title} {\bibinfo {title} {{PSR} {J0952}−0607: {The} {Fastest} and {Heaviest} {Known} {Galactic} {Neutron} {Star}},\ }\href {https://doi.org/10.3847/2041-8213/ac8007} {\bibfield  {journal} {\bibinfo  {journal} {The Astrophysical Journal Letters}\ }\textbf {\bibinfo {volume} {934}},\ \bibinfo {pages} {L17} (\bibinfo {year} {2022})}\BibitemShut {NoStop}%
\bibitem [{\citenamefont {Terrell}\ and\ \citenamefont {Scott}(1992)}]{terrell_variable_1992}%
  \BibitemOpen
  \bibfield  {author} {\bibinfo {author} {\bibfnamefont {G.~R.}\ \bibnamefont {Terrell}}\ and\ \bibinfo {author} {\bibfnamefont {D.~W.}\ \bibnamefont {Scott}},\ }\bibfield  {title} {\bibinfo {title} {Variable {Kernel} {Density} {Estimation}},\ }\href {https://www.jstor.org/stable/2242011} {\bibfield  {journal} {\bibinfo  {journal} {The Annals of Statistics}\ }\textbf {\bibinfo {volume} {20}},\ \bibinfo {pages} {1236} (\bibinfo {year} {1992})}\BibitemShut {NoStop}%
\bibitem [{\citenamefont {Papamakarios}\ \emph {et~al.}(2021)\citenamefont {Papamakarios}, \citenamefont {Nalisnick}, \citenamefont {Rezende}, \citenamefont {Mohamed},\ and\ \citenamefont {Lakshminarayanan}}]{papamakarios_normalizing_2021}%
  \BibitemOpen
  \bibfield  {author} {\bibinfo {author} {\bibfnamefont {G.}~\bibnamefont {Papamakarios}}, \bibinfo {author} {\bibfnamefont {E.}~\bibnamefont {Nalisnick}}, \bibinfo {author} {\bibfnamefont {D.~J.}\ \bibnamefont {Rezende}}, \bibinfo {author} {\bibfnamefont {S.}~\bibnamefont {Mohamed}},\ and\ \bibinfo {author} {\bibfnamefont {B.}~\bibnamefont {Lakshminarayanan}},\ }\bibfield  {title} {\bibinfo {title} {Normalizing {Flows} for {Probabilistic} {Modeling} and {Inference}},\ }\href {http://jmlr.org/papers/v22/19-1028.html} {\bibfield  {journal} {\bibinfo  {journal} {Journal of Machine Learning Research}\ }\textbf {\bibinfo {volume} {22}},\ \bibinfo {pages} {1} (\bibinfo {year} {2021})}\BibitemShut {NoStop}%
\bibitem [{\citenamefont {Papamakarios}\ \emph {et~al.}(2017)\citenamefont {Papamakarios}, \citenamefont {Pavlakou},\ and\ \citenamefont {Murray}}]{papamakarios_masked_2017}%
  \BibitemOpen
  \bibfield  {author} {\bibinfo {author} {\bibfnamefont {G.}~\bibnamefont {Papamakarios}}, \bibinfo {author} {\bibfnamefont {T.}~\bibnamefont {Pavlakou}},\ and\ \bibinfo {author} {\bibfnamefont {I.}~\bibnamefont {Murray}},\ }\bibfield  {title} {\bibinfo {title} {Masked {Autoregressive} {Flow} for {Density} {Estimation}},\ }in\ \href {https://proceedings.neurips.cc/paper_files/paper/2017/hash/6c1da886822c67822bcf3679d04369fa-Abstract.html} {\emph {\bibinfo {booktitle} {Advances in {Neural} {Information} {Processing} {Systems}}}},\ Vol.~\bibinfo {volume} {30}\ (\bibinfo  {publisher} {Curran Associates, Inc.},\ \bibinfo {year} {2017})\BibitemShut {NoStop}%
\bibitem [{\citenamefont {Germain}\ \emph {et~al.}(2015)\citenamefont {Germain}, \citenamefont {Gregor}, \citenamefont {Murray},\ and\ \citenamefont {Larochelle}}]{germain_made_2015}%
  \BibitemOpen
  \bibfield  {author} {\bibinfo {author} {\bibfnamefont {M.}~\bibnamefont {Germain}}, \bibinfo {author} {\bibfnamefont {K.}~\bibnamefont {Gregor}}, \bibinfo {author} {\bibfnamefont {I.}~\bibnamefont {Murray}},\ and\ \bibinfo {author} {\bibfnamefont {H.}~\bibnamefont {Larochelle}},\ }\href {https://doi.org/10.48550/arXiv.1502.03509} {\bibinfo {title} {{MADE}: {Masked} {Autoencoder} for {Distribution} {Estimation}}} (\bibinfo {year} {2015}),\ \bibinfo {note} {arXiv:1502.03509 [cs]}\BibitemShut {NoStop}%
\bibitem [{\citenamefont {Rozet}\ \emph {et~al.}(2022)\citenamefont {Rozet}, \citenamefont {Divo},\ and\ \citenamefont {Schnake}}]{rozet2022zuko}%
  \BibitemOpen
  \bibfield  {author} {\bibinfo {author} {\bibfnamefont {F.}~\bibnamefont {Rozet}}, \bibinfo {author} {\bibfnamefont {F.}~\bibnamefont {Divo}},\ and\ \bibinfo {author} {\bibfnamefont {S.}~\bibnamefont {Schnake}},\ }\bibfield  {title} {\bibinfo {title} {Zuko: normalizing flows in pytorch},\ }\href@noop {} {\bibfield  {journal} {\bibinfo  {journal} {Available at Zenodo: https://doi. org/10.5281/zenodo}\ }\textbf {\bibinfo {volume} {7625672}} (\bibinfo {year} {2022})}\BibitemShut {NoStop}%
\bibitem [{\citenamefont {Goodfellow}\ \emph {et~al.}(2016)\citenamefont {Goodfellow}, \citenamefont {Bengio},\ and\ \citenamefont {Courville}}]{Goodfellow-et-al-2016}%
  \BibitemOpen
  \bibfield  {author} {\bibinfo {author} {\bibfnamefont {I.}~\bibnamefont {Goodfellow}}, \bibinfo {author} {\bibfnamefont {Y.}~\bibnamefont {Bengio}},\ and\ \bibinfo {author} {\bibfnamefont {A.}~\bibnamefont {Courville}},\ }\href@noop {} {\emph {\bibinfo {title} {Deep Learning}}}\ (\bibinfo  {publisher} {MIT Press},\ \bibinfo {year} {2016})\ \bibinfo {note} {\url{http://www.deeplearningbook.org}}\BibitemShut {NoStop}%
\bibitem [{\citenamefont {Kingma}\ and\ \citenamefont {Ba}(2017)}]{kingma2017adammethodstochasticoptimization}%
  \BibitemOpen
  \bibfield  {author} {\bibinfo {author} {\bibfnamefont {D.~P.}\ \bibnamefont {Kingma}}\ and\ \bibinfo {author} {\bibfnamefont {J.}~\bibnamefont {Ba}},\ }\href {https://arxiv.org/abs/1412.6980} {\bibinfo {title} {Adam: A method for stochastic optimization}} (\bibinfo {year} {2017}),\ \Eprint {https://arxiv.org/abs/1412.6980} {arXiv:1412.6980 [cs.LG]} \BibitemShut {NoStop}%
\bibitem [{noa()}]{noauthor_cosineannealinglr_nodate}%
  \BibitemOpen
  \href {https://docs.pytorch.org/docs/stable/generated/torch.optim.lr_scheduler.CosineAnnealingLR.html} {\bibinfo {title} {{CosineAnnealingLR} — {PyTorch} 2.14 documentation}}\BibitemShut {NoStop}%
\bibitem [{\citenamefont {developers}(2021)}]{onnxruntime}%
  \BibitemOpen
  \bibfield  {author} {\bibinfo {author} {\bibfnamefont {O.~R.}\ \bibnamefont {developers}},\ }\href@noop {} {\bibinfo {title} {Onnx runtime}},\ \bibinfo {howpublished} {\url{https://onnxruntime.ai/}} (\bibinfo {year} {2021}),\ \bibinfo {note} {version: x.y.z}\BibitemShut {NoStop}%
\bibitem [{\citenamefont {Akiba}\ \emph {et~al.}(2019)\citenamefont {Akiba}, \citenamefont {Sano}, \citenamefont {Yanase}, \citenamefont {Ohta},\ and\ \citenamefont {Koyama}}]{akiba_optuna_2019}%
  \BibitemOpen
  \bibfield  {author} {\bibinfo {author} {\bibfnamefont {T.}~\bibnamefont {Akiba}}, \bibinfo {author} {\bibfnamefont {S.}~\bibnamefont {Sano}}, \bibinfo {author} {\bibfnamefont {T.}~\bibnamefont {Yanase}}, \bibinfo {author} {\bibfnamefont {T.}~\bibnamefont {Ohta}},\ and\ \bibinfo {author} {\bibfnamefont {M.}~\bibnamefont {Koyama}},\ }\bibfield  {title} {\bibinfo {title} {Optuna: {A} {Next}-generation {Hyperparameter} {Optimization} {Framework}},\ }in\ \href {https://doi.org/10.1145/3292500.3330701} {\emph {\bibinfo {booktitle} {Proceedings of the 25th {ACM} {SIGKDD} {International} {Conference} on {Knowledge} {Discovery} \& {Data} {Mining}}}},\ \bibinfo {series and number} {{KDD} '19}\ (\bibinfo  {publisher} {Association for Computing Machinery},\ \bibinfo {address} {New York, NY, USA},\ \bibinfo {year} {2019})\ pp.\ \bibinfo {pages} {2623--2631}\BibitemShut {NoStop}%
\bibitem [{\citenamefont {Moritz}\ \emph {et~al.}(2018)\citenamefont {Moritz}, \citenamefont {Nishihara}, \citenamefont {Wang}, \citenamefont {Tumanov}, \citenamefont {Liaw} \emph {et~al.}}]{moritz_ray_2018}%
  \BibitemOpen
  \bibfield  {author} {\bibinfo {author} {\bibfnamefont {P.}~\bibnamefont {Moritz}}, \bibinfo {author} {\bibfnamefont {R.}~\bibnamefont {Nishihara}}, \bibinfo {author} {\bibfnamefont {S.}~\bibnamefont {Wang}}, \bibinfo {author} {\bibfnamefont {A.}~\bibnamefont {Tumanov}}, \bibinfo {author} {\bibfnamefont {R.}~\bibnamefont {Liaw}}, \emph {et~al.},\ }\href {https://doi.org/10.48550/arXiv.1712.05889} {\bibinfo {title} {Ray: {A} {Distributed} {Framework} for {Emerging} {AI} {Applications}}} (\bibinfo {year} {2018}),\ \bibinfo {note} {arXiv:1712.05889 [cs.DC]}\BibitemShut {NoStop}%
\bibitem [{\citenamefont {Foreman-Mackey}\ \emph {et~al.}(2013)\citenamefont {Foreman-Mackey}, \citenamefont {Hogg}, \citenamefont {Lang},\ and\ \citenamefont {Goodman}}]{foreman-mackey_emcee_2013}%
  \BibitemOpen
  \bibfield  {author} {\bibinfo {author} {\bibfnamefont {D.}~\bibnamefont {Foreman-Mackey}}, \bibinfo {author} {\bibfnamefont {D.~W.}\ \bibnamefont {Hogg}}, \bibinfo {author} {\bibfnamefont {D.}~\bibnamefont {Lang}},\ and\ \bibinfo {author} {\bibfnamefont {J.}~\bibnamefont {Goodman}},\ }\bibfield  {title} {\bibinfo {title} {emcee: {The} {MCMC} {Hammer}},\ }\href {https://doi.org/10.1086/670067} {\bibfield  {journal} {\bibinfo  {journal} {Publications of the Astronomical Society of the Pacific}\ }\textbf {\bibinfo {volume} {125}},\ \bibinfo {pages} {306} (\bibinfo {year} {2013})}\BibitemShut {NoStop}%
\bibitem [{\citenamefont {{LIGO Scientific Collaboration}}\ \emph {et~al.}(2018)\citenamefont {{LIGO Scientific Collaboration}}, \citenamefont {{Virgo Collaboration}},\ and\ \citenamefont {{KAGRA Collaboration}}}]{lalsuite}%
  \BibitemOpen
  \bibfield  {author} {\bibinfo {author} {\bibnamefont {{LIGO Scientific Collaboration}}}, \bibinfo {author} {\bibnamefont {{Virgo Collaboration}}},\ and\ \bibinfo {author} {\bibnamefont {{KAGRA Collaboration}}},\ }\href {https://doi.org/10.7935/GT1W-FZ16} {\bibinfo {title} {{LVK} {A}lgorithm {L}ibrary - {LALS}uite}},\ \bibinfo {howpublished} {Free software (GPL)} (\bibinfo {year} {2018})\BibitemShut {NoStop}%
\bibitem [{\citenamefont {Colloms}\ \emph {et~al.}(2025)\citenamefont {Colloms}, \citenamefont {Berry}, \citenamefont {Veitch},\ and\ \citenamefont {Zevin}}]{colloms_exploring_2025}%
  \BibitemOpen
  \bibfield  {author} {\bibinfo {author} {\bibfnamefont {S.}~\bibnamefont {Colloms}}, \bibinfo {author} {\bibfnamefont {C.~P.~L.}\ \bibnamefont {Berry}}, \bibinfo {author} {\bibfnamefont {J.}~\bibnamefont {Veitch}},\ and\ \bibinfo {author} {\bibfnamefont {M.}~\bibnamefont {Zevin}},\ }\bibfield  {title} {\bibinfo {title} {Exploring the {Evolution} of {Gravitational}-wave {Emitters} with {Efficient} {Emulation}: {Constraining} the {Origins} of {Binary} {Black} {Holes} {Using} {Normalizing} {Flows}},\ }\href {https://doi.org/10.3847/1538-4357/ade546} {\bibfield  {journal} {\bibinfo  {journal} {The Astrophysical Journal}\ }\textbf {\bibinfo {volume} {988}},\ \bibinfo {pages} {189} (\bibinfo {year} {2025})}\BibitemShut {NoStop}%
\bibitem [{\citenamefont {Wang}\ \emph {et~al.}(2025)\citenamefont {Wang}, \citenamefont {Chi},\ and\ \citenamefont {Dinner}}]{wang_mitigating_2025}%
  \BibitemOpen
  \bibfield  {author} {\bibinfo {author} {\bibfnamefont {Y.}~\bibnamefont {Wang}}, \bibinfo {author} {\bibfnamefont {C.}~\bibnamefont {Chi}},\ and\ \bibinfo {author} {\bibfnamefont {A.~R.}\ \bibnamefont {Dinner}},\ }\href {https://doi.org/10.48550/arXiv.2505.03652} {\bibinfo {title} {Mitigating mode collapse in normalizing flows by annealing with an adaptive schedule: {Application} to parameter estimation}} (\bibinfo {year} {2025}),\ \bibinfo {note} {arXiv:2505.03652 [cs]}\BibitemShut {NoStop}%
\bibitem [{\citenamefont {Quinn-Vitabile}\ \emph {et~al.}(2026)\citenamefont {Quinn-Vitabile}, \citenamefont {Creighton}, \citenamefont {Ghosh},\ and\ \citenamefont {Camilo}}]{Joseph2026}%
  \BibitemOpen
  \bibfield  {author} {\bibinfo {author} {\bibfnamefont {J.~D.}\ \bibnamefont {Quinn-Vitabile}}, \bibinfo {author} {\bibfnamefont {J.}~\bibnamefont {Creighton}}, \bibinfo {author} {\bibfnamefont {S.}~\bibnamefont {Ghosh}},\ and\ \bibinfo {author} {\bibfnamefont {M.}~\bibnamefont {Camilo}},\ }\bibfield  {title} {\bibinfo {title} {Inferring the neutron star equation of state from multiple compact binary merger observations: a study of systematics}} (\bibinfo {year} {2026}),\ \bibinfo {note} {manuscript in preparation}\BibitemShut {NoStop}%
\bibitem [{\citenamefont {Durkan}\ \emph {et~al.}(2019)\citenamefont {Durkan}, \citenamefont {Bekasov}, \citenamefont {Murray},\ and\ \citenamefont {Papamakarios}}]{durkan_neural_2019}%
  \BibitemOpen
  \bibfield  {author} {\bibinfo {author} {\bibfnamefont {C.}~\bibnamefont {Durkan}}, \bibinfo {author} {\bibfnamefont {A.}~\bibnamefont {Bekasov}}, \bibinfo {author} {\bibfnamefont {I.}~\bibnamefont {Murray}},\ and\ \bibinfo {author} {\bibfnamefont {G.}~\bibnamefont {Papamakarios}},\ }\bibfield  {title} {\bibinfo {title} {Neural {Spline} {Flows}},\ }in\ \href {https://proceedings.neurips.cc/paper_files/paper/2019/hash/7ac71d433f282034e088473244df8c02-Abstract.html} {\emph {\bibinfo {booktitle} {Advances in {Neural} {Information} {Processing} {Systems}}}},\ Vol.~\bibinfo {volume} {32}\ (\bibinfo  {publisher} {Curran Associates, Inc.},\ \bibinfo {year} {2019})\BibitemShut {NoStop}%
\bibitem [{\citenamefont {Ghosh}\ \emph {et~al.}(2021{\natexlab{b}})\citenamefont {Ghosh}, \citenamefont {Liu}, \citenamefont {Creighton}, \citenamefont {Kastaun}, \citenamefont {Pratten},\ and\ \citenamefont {Magana}}]{ghosh_dataset_2021}%
  \BibitemOpen
  \bibfield  {author} {\bibinfo {author} {\bibfnamefont {S.}~\bibnamefont {Ghosh}}, \bibinfo {author} {\bibfnamefont {X.}~\bibnamefont {Liu}}, \bibinfo {author} {\bibfnamefont {J.}~\bibnamefont {Creighton}}, \bibinfo {author} {\bibfnamefont {W.}~\bibnamefont {Kastaun}}, \bibinfo {author} {\bibfnamefont {G.}~\bibnamefont {Pratten}},\ and\ \bibinfo {author} {\bibfnamefont {I.}~\bibnamefont {Magana}},\ }\href {https://doi.org/10.5281/zenodo.4679013} {\bibinfo {title} {Dataset for {Rapid} model comparison of equations of state from gravitational wave observation of binary neutron star coalescences}},\ \bibinfo {howpublished} {Zenodo dataset} (\bibinfo {year} {2021}{\natexlab{b}}),\ \bibinfo {note} {dataset}\BibitemShut {NoStop}%
\bibitem [{\citenamefont {Miller}\ \emph {et~al.}(2019{\natexlab{b}})\citenamefont {Miller}, \citenamefont {Lamb}, \citenamefont {Dittmann}, \citenamefont {Bogdanov}, \citenamefont {Arzoumanian} \emph {et~al.}}]{miller_nicer_2019}%
  \BibitemOpen
  \bibfield  {author} {\bibinfo {author} {\bibfnamefont {M.~C.}\ \bibnamefont {Miller}}, \bibinfo {author} {\bibfnamefont {F.~K.}\ \bibnamefont {Lamb}}, \bibinfo {author} {\bibfnamefont {A.~J.}\ \bibnamefont {Dittmann}}, \bibinfo {author} {\bibfnamefont {S.}~\bibnamefont {Bogdanov}}, \bibinfo {author} {\bibfnamefont {Z.}~\bibnamefont {Arzoumanian}}, \emph {et~al.},\ }\href {https://doi.org/10.5281/zenodo.3473466} {\bibinfo {title} {{NICER} {PSR} {J0030}+0451 {Illinois}-{Maryland} {MCMC} {Samples}}},\ \bibinfo {howpublished} {Zenodo dataset} (\bibinfo {year} {2019}{\natexlab{b}}),\ \bibinfo {note} {dataset}\BibitemShut {NoStop}%
\bibitem [{\citenamefont {Choudhury}\ \emph {et~al.}(2024)\citenamefont {Choudhury}, \citenamefont {Salmi}, \citenamefont {Vinciguerra}, \citenamefont {Riley}, \citenamefont {Kini} \emph {et~al.}}]{choudhury_reproduction_2024}%
  \BibitemOpen
  \bibfield  {author} {\bibinfo {author} {\bibfnamefont {D.}~\bibnamefont {Choudhury}}, \bibinfo {author} {\bibfnamefont {T.}~\bibnamefont {Salmi}}, \bibinfo {author} {\bibfnamefont {S.}~\bibnamefont {Vinciguerra}}, \bibinfo {author} {\bibfnamefont {T.}~\bibnamefont {Riley}}, \bibinfo {author} {\bibfnamefont {Y.}~\bibnamefont {Kini}}, \emph {et~al.},\ }\href {https://doi.org/10.5281/zenodo.13766753} {\bibinfo {title} {Reproduction package for: '{A} {NICER} {View} of the {Nearest} and {Brightest} {Millisecond} {Pulsar}: {PSR} {J0437}–4715'}} (\bibinfo {year} {2024})\BibitemShut {NoStop}%
\bibitem [{\citenamefont {Salmi}\ \emph {et~al.}(2024)\citenamefont {Salmi}, \citenamefont {Choudhury}, \citenamefont {Kini}, \citenamefont {Riley}, \citenamefont {Vinciguerra} \emph {et~al.}}]{salmi_data_2024}%
  \BibitemOpen
  \bibfield  {author} {\bibinfo {author} {\bibfnamefont {T.}~\bibnamefont {Salmi}}, \bibinfo {author} {\bibfnamefont {D.}~\bibnamefont {Choudhury}}, \bibinfo {author} {\bibfnamefont {Y.}~\bibnamefont {Kini}}, \bibinfo {author} {\bibfnamefont {T.}~\bibnamefont {Riley}}, \bibinfo {author} {\bibfnamefont {S.}~\bibnamefont {Vinciguerra}}, \emph {et~al.},\ }\href {https://doi.org/10.5281/zenodo.10519473} {\bibinfo {title} {Data and {Software} for: '{The} {Radius} of the {High}-mass {Pulsar} {PSR} {J0740}+6620 with 3.6 yr of {NICER} {Data}'}} (\bibinfo {year} {2024})\BibitemShut {NoStop}%
\bibitem [{\citenamefont {Flanagan}\ and\ \citenamefont {Hinderer}(2008)}]{flanagan_constraining_2008}%
  \BibitemOpen
  \bibfield  {author} {\bibinfo {author} {\bibfnamefont {E.~E.}\ \bibnamefont {Flanagan}}\ and\ \bibinfo {author} {\bibfnamefont {T.}~\bibnamefont {Hinderer}},\ }\bibfield  {title} {\bibinfo {title} {Constraining neutron star tidal {Love} numbers with gravitational wave detectors},\ }\href {https://doi.org/10.1103/PhysRevD.77.021502} {\bibfield  {journal} {\bibinfo  {journal} {Physical Review D}\ }\textbf {\bibinfo {volume} {77}},\ \bibinfo {pages} {021502} (\bibinfo {year} {2008})},\ \bibinfo {note} {arXiv:0709.1915 [astro-ph]}\BibitemShut {NoStop}%
\bibitem [{\citenamefont {Wade}\ \emph {et~al.}(2014)\citenamefont {Wade}, \citenamefont {Creighton}, \citenamefont {Ochsner}, \citenamefont {Lackey}, \citenamefont {Farr}, \citenamefont {Littenberg},\ and\ \citenamefont {Raymond}}]{wade_systematic_2014}%
  \BibitemOpen
  \bibfield  {author} {\bibinfo {author} {\bibfnamefont {L.}~\bibnamefont {Wade}}, \bibinfo {author} {\bibfnamefont {J.~D.}\ \bibnamefont {Creighton}}, \bibinfo {author} {\bibfnamefont {E.}~\bibnamefont {Ochsner}}, \bibinfo {author} {\bibfnamefont {B.~D.}\ \bibnamefont {Lackey}}, \bibinfo {author} {\bibfnamefont {B.~F.}\ \bibnamefont {Farr}}, \bibinfo {author} {\bibfnamefont {T.~B.}\ \bibnamefont {Littenberg}},\ and\ \bibinfo {author} {\bibfnamefont {V.}~\bibnamefont {Raymond}},\ }\bibfield  {title} {\bibinfo {title} {Systematic and statistical errors in a {Bayesian} approach to the estimation of the neutron-star equation of state using advanced gravitational wave detectors},\ }\href {https://doi.org/10.1103/PhysRevD.89.103012} {\bibfield  {journal} {\bibinfo  {journal} {Physical Review D}\ }\textbf {\bibinfo {volume} {89}},\ \bibinfo {pages} {103012} (\bibinfo {year} {2014})}\BibitemShut {NoStop}%
\end{thebibliography}%

\end{document}